\documentclass[universe,article,accept,moreauthors]{Definitions/mdpi}
\graphicspath{{Definitions/}}
\usepackage{threeparttable}
\usepackage{xcolor}

\firstpage{1} 
\pubvolume{1}
\issuenum{1}
\articlenumber{0}
\pubyear{2026}
\copyrightyear{2026}
\externaleditor{Firstname Lastname} 
\datereceived{27 July 2026} 
\daterevised{15 September 2026} 
\dateaccepted{17 September 2026} 
\datepublished{ } 

\Title{The Linear Response of the CMB-Inferred Hubble Constant to Perturbations in the Expansion History}

\Author{Olga Avsajanishvili $^{1,2,}$*\orcidA{}, Øyvind G. Grøn $^{3,4}$\orcidB{}}

\AuthorNames{Olga Avsajanishvili, Øyvind G. Grøn}

\address{%
$^{1}$ \quad Evgeni Kharadze Georgian National Astrophysical Observatory, Tbilisi 0179, Georgia\\
$^{2}$ \quad School of Natural Sciences and Medicine, Ilia State University, 3/5 Cholokashvili Ave., Tbilisi 0162, Georgia\\
$^{3}$ \quad Faculty of Technology, Art and Design, Oslo Metropolitan University, 0130 Oslo, Norway; oyvind.gron.no@gmail.com\\
$^{4}$ \quad Institute of Physics, University of Oslo, 0136 Oslo, Norway}

\corres{Correspondence: olga.avsad@gmail.com}

\abstract{We develop a model-independent response-window formalism that describes how small perturbations of the cosmological expansion history around that of the standard $\Lambda$CDM model affect the Hubble constant, $H_0$, inferred from the cosmic microwave background (CMB) acoustic-scale constraint. The formalism is independent of the physical origin of the perturbation, which may, for example, arise from a modification of the dark-energy contribution to the expansion history. By considering perturbations at fixed physical matter and radiation densities, we derive a first-order functional relation in which the response is determined by a single projection of the expansion-history perturbation onto a signed response kernel. The kernel is normalized by the difference between the pre-recombination sound-horizon and post-recombination distance contributions, with the latter dominating for the fiducial cosmology. We show that the resulting response window is strongly localized at late times, with an effective redshift $z_{\rm eff}\simeq0.46$ and a dominant contribution concentrated near the present epoch. Numerical tests demonstrate substantial sensitivity to the temporal profile of smooth perturbations, while perturbations with identical kernel projections are linearly equivalent in their effect on the inferred $H_0$. The formalism provides a model-independent framework for quantifying and comparing the CMB response to modifications of the late-time expansion history.
}

\keyword{Hubble constant; Hubble tension; cosmic microwave background;
acoustic scale; \textls[-15]{response-window formalism; response kernel; expansion history; functional degeneracy}}

\begin{document}

\section{Introduction}\label{section:1}

The standard spatially flat $\Lambda$ cold dark matter ($\Lambda$CDM) cosmological model provides an exceptionally successful description of the observed Universe. It accurately reproduces a broad range of cosmological observations, including measurements of the cosmic microwave background (CMB) \cite{Planck:2018vyg}, Type Ia supernovae~\cite{Scolnic:2017caz}, baryon acoustic oscillations (BAO) \cite{Alam:2020sor}, galaxy clustering~\cite{DESI:2024qwx}, and~weak gravitational lensing~\cite{DES:2021wwk}.  The~remarkable consistency among these independent probes has established the $\Lambda$CDM model as the reference framework for precision~cosmology.

Among these probes, the~CMB provides some of the most stringent constraints on
the fundamental cosmological parameters. In~particular, observations by the $Planck$ Collaboration determine the key parameters of the $\Lambda$CDM model with sub-percent precision~\cite{Planck:2018vyg,Planck:2018nkj}. This remarkable precision makes the CMB the primary benchmark for testing extensions of the standard $\Lambda$CDM cosmological~model.

Despite these successes, several statistically significant tensions have emerged between independent cosmological observations~\citep{Perivolaropoulos:2021jda,DiValentino:2022fjm,Abdalla:2022yfr,Peebles:2022akh,Vagnozzi:2023nrq,Akarsu:2024lcdm}. The~most notable example is the Hubble tension, namely the discrepancy between the value of the Hubble constant inferred from CMB observations within the $\Lambda$CDM framework and that obtained from local distance-ladder measurements performed by the Supernova $H_0$ for the Equation of State (SH0ES) team~\citep{Riess:2021jrx}. Depending on the adopted data sets, the~disagreement reaches the $4$--$6\sigma$ level and has persisted through multiple observational campaigns and increasingly sophisticated observational analyses~\cite{Verde:2019ivm,DiValentino:2021izs,Wang:2026jxd,RoyChoudhury:2026yyk,Li:2026asg}. Resolving this tension has become one of the central challenges of contemporary observational~cosmology.

We proposed that resolutions of the Hubble tension may be grouped into three broad classes: lowering the late-Universe value of the Hubble constant, increasing its early-Universe value, or~modifying both simultaneously. Much of the theoretical effort has focused on the second possibility, in~particular, by modifying the pre-recombination expansion history in order to reduce the sound horizon. At~the same time, increasing attention has been given to modifications of the late-time expansion history, including dynamical dark energy, as~a possible source of shifts in the inferred value of $H_0$. Recent studies have emphasized that the extent to which late-time physics can modify the CMB-inferred Hubble constant depends on the interplay between the acoustic scale, the~distance to last scattering, and~the assumed background cosmology. This motivates a direct examination of the response of the acoustic-scale constraint to perturbations of the expansion history, rather than relying on conclusions drawn from individual~parameterizations.
 
Broadly speaking, proposed resolutions of the Hubble tension may be grouped into three broad classes: lowering the late-Universe value of the Hubble constant, increasing its early-Universe value, or modifying both simultaneously. Much of the theoretical effort has focused on the second possibility, in particular by modifying the pre-recombination expansion history through departures from the standard $\Lambda$CDM cosmology. Recent studies have also emphasized that the interpretation of the Hubble tension depends on how the early- and late-Universe determinations of $H_0$ are compared. 
Turner and Huterer~\cite{Turner:2026zlj} showed that allowing for late-time dynamical dark-energy models favored by the Dark Energy Spectroscopic Instrument (DESI) data~\citep{DESI:2025hao} can lower the locally inferred value of $H_0$, although the magnitude of this shift depends on the combination of data considered. In contrast, Efstathiou~\cite{Efstathiou:2026fax} argued that the CMB–distance- ladder discrepancy is largely insensitive to the assumed late-time expansion history and 
that resolving the tension may require physics beyond the presently suggested forms of evolving dark energy. From a broader philosophical perspective, Wolf~ 
\cite{pittphilsci30472} has emphasized that the existence of the Hubble tension does not undermine the $\Lambda$CDM model as a successful framework for describing the Universe.

The persistence of the Hubble tension has therefore motivated an extensive search for extensions of the standard $\Lambda$CDM cosmological model. One broad class of proposals modifies the expansion history before recombination in order to reduce the sound horizon, as~realized, for~example, in~early dark energy models~\cite{Poulin:2019ohp,Smith:2020rxx,Knox:2020,Karwal:2021vpk,Poulin:2023bwe}. Other approaches invoke non-standard recombination physics
~\cite{Hill:2020osr}, interactions between dark matter and dark energy
~\cite{Wang:2016lxa,DiValentino:2017iww,Amendola:2020ltt,vanderWesthuizen:2025rip,Zhai:2026uwr,Avsajanishvili:2026fqi}.
Additional possibilities include scalar-field dark-energy models,
including $\phi$CDM models~\cite{Peebles:2002gy,Amendola:2015ksp,Avsajanishvili:2023jcl}
and phenomenological modifications of gravity
~\cite{Clifton:2011jh,Joyce:2016vqv,Linder:2016wqw,DiValentino:2021izs,Montani:2025nmz,
Hashim:2026yoy}. Although~these scenarios differ substantially in their physical motivation, they share a common objective: to modify the cosmological expansion history in such a way that the CMB-inferred value of $H_0$ is shifted while maintaining consistency with the observed CMB anisotropy~spectrum.

A fundamental aspect of all CMB-based determinations of the Hubble constant is that they do not measure $H_0$ directly. Instead, $H_0$ is inferred from the measured acoustic scale in combination with a cosmological model. The~relevant constraint is therefore non-local in time: it depends on integrated quantities that accumulate contributions from different epochs of the expansion history. In~particular, the~acoustic scale
\begin{equation}
\theta_*=\frac{r_s(a_{\rm rec})}{D_M(a_{\rm rec})}
\end{equation}
is determined by the interplay between the comoving sound horizon accumulated before recombination and the comoving distance to the last-scattering surface. A~perturbation of the expansion history can consequently affect the inferred $H_0$ through both contributions, with~their relative importance determined by the corresponding response~weights.

This non-local character of CMB inference has long been recognized in analytical studies of acoustic oscillations and cosmological distance measures. Both the comoving sound horizon and the comoving distance accumulate information over extended intervals of cosmic history and therefore respond to modifications of the Hubble parameter, $H(a)$, where $a$ is the scale factor, through integral relations rather than through its local value at a single epoch~\cite{Hu:1995en,EisensteinHu1998,HuDodelson2002,Knox:2003,Weinberg:2008zzc,Dodelson:2021}. From~this perspective, the~CMB acoustic scale is naturally viewed as an integral observable whose response can, in~principle, be resolved into contributions from different~epochs.

This non-local nature of CMB inference also underlies the well-known geometric degeneracy of the CMB. Different cosmological models may produce nearly identical angular power spectra provided that they preserve the observed acoustic angular scale, despite having substantially different expansion histories~\cite{Bond:1997wr,EisensteinHu1998,EfstathiouBond1999}. This degeneracy reflects the fact that the acoustic scale depends primarily on integrated cosmological distances and the sound horizon rather than directly on the local value of the expansion rate. It also suggests that a functional description of the acoustic-scale response may provide a useful way of identifying which combinations of expansion histories are actually distinguishable by the~CMB.

Related ideas have been developed in the construction of CMB distance priors and compressed likelihoods, where much of the information relevant for late-time cosmology is summarized by a small number of effective distance variables instead of the full CMB power spectra~\cite{Wang:2007,Planck:2018vyg}. These approaches demonstrate that the CMB effectively constrains a restricted set of integrated combinations of the cosmological background. However, they do not directly provide the functional response of the acoustic-scale constraint to a continuous perturbation of the expansion~history.

More generally, recent developments in cosmological inference have increasingly emphasized functional descriptions of cosmological observables. Rather than representing observables solely as functions of a finite set of cosmological parameters, functional approaches investigate their sensitivity to continuous changes in the underlying cosmological evolution, providing a more transparent characterization of parameter degeneracies and information content~\cite{Tegmark1997,Huterer2003,Heavens2007,Mortonson2011}. Such an approach is particularly natural for the CMB acoustic scale, whose defining quantities are themselves integrals over the expansion~history.

The purpose of the present work is to develop such a description in a model-independent form. Instead of assuming a particular dark-energy model, equation of state, or~parameterization of modified gravity, we consider a small perturbation of the dark-energy contribution to the expansion history around a reference $\Lambda$CDM background. We then vary $H_0$ while keeping the physical matter and radiation densities fixed and derive, from~first principles, the~corresponding first-order response of the acoustic-scale~constraint.

The resulting relation expresses the fractional shift in the CMB-inferred Hubble constant as a linear functional of the perturbation, $\delta f(a)$. This functional can be written as a projection onto a single signed response kernel defined over the full expansion history. The~kernel combines the pre-recombination contribution associated with the sound horizon with the post-recombination contribution associated with the distance to last scattering. The~overall normalization is set by the difference between these two contributions, allowing their relative importance to be quantified directly rather than inferred from a particular dark-energy~parameterization.

A central question is therefore where this response is actually localized in cosmic time. The~resulting response kernel shows that the dominant contribution is overwhelmingly associated with the post-recombination expansion history at low redshift. For~the fiducial cosmology, the~pre-recombination contribution to the normalization is negligible, while the normalized response window is strongly concentrated at late times. We quantify this localization through the cumulative response and its effective epoch, finding an effective redshift of $z_{\rm eff}\simeq0.46$ and a dominant high-weight contribution concentrated in a narrow interval close to the present epoch. For~the fiducial cosmology, this result shows that the linear response of the CMB-inferred $H_0$ to perturbations of the dark-energy sector is governed primarily by the late-time distance contribution rather than by the sound horizon at~recombination.

The functional representation also reveals an exact linear degeneracy structure. At~first order, two physically different perturbations that have the same projection onto the \mbox{response} kernel produce the same shift in the inferred Hubble constant. The~CMB acoustic-scale constraint therefore does not distinguish arbitrary expansion histories individually; rather, within~the linear-response regime, it measures a single kernel-weighted combination of them. This provides a natural way to compare different dark-energy histories independently of their particular~parameterization.

We test these properties using several classes of smooth benchmark perturbations. The~numerical tests demonstrate a strong dependence of the kernel projection on the temporal profile at fixed perturbation amplitude, verify the linear equivalence of perturbations with identical kernel projections, quantify the sensitivity of the response to changes in temporal shape, and~assess the accuracy of a simplified late-time approximation to the response normalization. Together, these tests illustrate how the response kernel acts as a temporal filter and provide quantitative checks of the response-window~construction.

Finally, the~magnitude and domain of validity of the linear response are examined in relation to late-time modifications of the expansion history. The~benchmark results show that the response coefficient for smooth late-time perturbations can be substantial: a shift in the CMB-inferred $H_0$ comparable to the observed Hubble tension would formally require a perturbation amplitude of order unity for the representative profiles considered here. This observation does not constitute a perturbative solution of the Hubble tension, because~such amplitudes lie outside the regime in which first-order response theory can be expected to remain quantitatively reliable. Rather, it identifies the boundary between the controlled linear regime and the regime in which higher-order response terms and the full nonlinear expansion history must be taken into account. The~response-window formalism should therefore be viewed as a model-independent linear framework for quantifying the sensitivity of the acoustic-scale constraint, identifying the epochs to which it responds most strongly, comparing physically different expansion histories through their kernel projections, and~providing a controlled starting point for the study of specific late-time modifications of the cosmological expansion~history.

The paper is organized as follows. Section~\ref{section:2} introduces the
linear response formalism for perturbations of the expansion history and
derives the first-order variation of the CMB acoustic scale.
Section~\ref{section:3} develops the functional structure of the response and
establishes the resulting continuous degeneracy of expansion histories.
Section~\ref{section:4} presents numerical tests of the response-window
formalism, including kernel-equivalence, sensitivity to the temporal
profile of perturbations, and~the accuracy of simplified approximations to
the response normalization. The~localization of the response
kernel and its physical interpretation, including its dominant
late-time contribution, are discussed in Section~\ref{section:5}, together
with the implications for dynamical dark-energy modifications. Finally,
the main conclusions are summarized in Section~\ref{section:6}.

\section{Linear Response Formalism for the CMB Acoustic~Scale}
\label{section:2}

\textls[-25]{We consider a spatially flat, homogeneous, and~isotropic Universe
described by the Friedmann--Lemaître--Robertson--Walker (FLRW) spacetime
with the metric: \mbox{$ds^2 = dt^2-a^2(t)d{\bf x}^2$}}, where $t$ is the cosmic time, ${\bf x}$
 are comoving spatial coordinates, and~$a(t)$ is the scale \mbox{factor~\cite{Weinberg:2008zzc, Dodelson:2021}
}. For simplicity, we denote the scale factor simply by $a$ throughout the rest of the paper. The~scale factor is normalized to unity at the present epoch, $a_0 \equiv a(t_0)=1$, so its relation to the cosmological redshift $z$ is given by $a = 1/(1 + z)$.

{A key observable from CMB measurements is the acoustic angular scale, $\theta_*$, at~\mbox{{recombination}}}
\begin{equation}\label{eq:theta}
\theta_* = \frac{r_s(a_{\rm rec})}{D_M(a_{\rm rec})},
\end{equation}
where \(a_{\rm rec}=(1+z_*)^{-1}\) is the scale factor at the epoch of recombination, \mbox{with \(z_*\simeq1090\)}, \(r_s(a_{\rm rec})\) is the comoving sound horizon at recombination, which is approximately \mbox{\(147\)--\(150\) Mpc}  in the standard $\Lambda$CDM model. The~quantity \(D_M(a_{\rm rec})\) denotes the comoving angular diameter distance to the last-scattering surface, which is approximately \(14\,{\rm Gpc}\) in the standard $\Lambda$CDM model~\cite{Hu:1995en,EisensteinHu1998,Planck:2018vyg}. Consequently, the~corresponding acoustic angular scale is approximately \(0.0175\) radians (\(\approx\)1\(^\circ\)).

For a flat Universe, these quantities are given by
\begin{equation}\label{eq:rss}
r_s(a_{\rm rec}) = \int_0^{a_{\rm rec}} \frac{c_s(a)}{a^2 H(a)}\, da,
\end{equation}
\begin{equation}\label{eq:dms}
D_M(a_{\rm rec}) = \int_{a_{\rm rec}}^{1} \frac{da}{a^2 H(a)},
\end{equation}
where \(H(a)\) is the Hubble expansion rate, and \(c_s(a)\) is the sound speed in the photon–baryon~plasma.

The sound speed in the tightly coupled photon–baryon plasma is given by
\begin{equation}\label{eq:csR}
c_s(a) = \frac{1}{\sqrt{3\left(1+R(a)\right)}},
\qquad
R(a)=\frac{3\rho_b(a)}{4\rho_\gamma(a)},
\end{equation}
as derived in standard treatments of photon–baryon acoustic oscillations~\cite{Hu:1995en}.

In a Universe with non-interacting baryon and photon gases, the~baryon and photon energy densities evolve with the scale factor as
\begin{equation}
\rho_b(a) = \rho_{b0}\, a^{-3}, \qquad
\rho_\gamma(a) = \rho_{\gamma 0}\, a^{-4},
\end{equation}
where $\rho_{b0}$ and $\rho_{\gamma 0}$ denote the present-day baryon and photon energy densities, respectively. Consequently, the~baryon–photon momentum density ratio entering the sound \mbox{speed becomes}
\begin{equation}\label{eq:Ra}
R(a) = \frac{3\rho_{b0}}{4\rho_{\gamma 0}}\, a\propto a.
\end{equation}

In what follows, we assume that the baryon--photon sector is fixed by
standard recombination physics and is therefore not perturbed. Consequently, \(R(a)\) and the sound speed \(c_s(a)\) remain unperturbed
\begin{equation}
\delta c_s(a)=0.
\end{equation}

Accordingly, we consider only perturbations of the background expansion
history induced by the dark-energy sector, while the baryon--photon fluid
is kept fixed by standard recombination physics and does not respond at
first order to perturbations in $H(a)$.

In the following, the~expansion history is treated as a perturbation around
a reference $\Lambda$CDM background
\[
H(a)\rightarrow H(a)+\delta H(a).
\]

All cosmological dependence therefore enters through the Hubble expansion
rate,
\begin{equation}\label{eq:H2}
H^2(a)=H_0^2E^2(a),
\end{equation}
where the dimensionless expansion rate is given by
\begin{equation}\label{eq:E2}
E^2(a)
=
\Omega_{m0}a^{-3}
+
\Omega_{r0}a^{-4}
+
\Omega_{{\rm de}0}X(a),
\end{equation}
here, $H_0$ is the Hubble parameter at the present epoch; $\Omega_{m0}$ and $\Omega_{r0}$ denote the present-day matter and radiation density parameters, respectively;
the function $X(a)=\rho_{\rm de}(a)/\rho_{\rm de0}$
describes the evolution of the dark-energy density relative to its present-day value, while
$\Omega_{{\rm de}0}=\rho_{\rm de0}/\rho_{\rm cr0}$
defines the current dark-energy density parameter of the reference background cosmology, $\rho_{\rm cr0}=3H_0^2/(8\pi G)$ is the critical density at the present epoch,  with~$G$ being Newton’s gravitational constant.
For the $\Lambda$CDM model,
$\Omega_{{\rm de}0}=\Omega_{\Lambda}$ and $X(a)=1$.

The first-order responses of the comoving sound horizon and the comoving
angular diameter distance, derived in Appendix A (Equations ~(\ref{eq:rs_final})
and (\ref{eq:dm1})), are given by
\begin{equation*}
\frac{\delta r_s}{r_s}
=
-\frac{1}{2}
\int_0^{a_{\rm rec}}
W_{r_s}(a)
\frac{\delta H^2(a)}{H^2(a)} \, da,
\end{equation*}

\begin{equation*}
\frac{\delta D_M}{D_M}
=
-\frac{1}{2}
\int_{a_{\rm rec}}^{1}
W_{D_M}(a)
\frac{\delta H^2(a)}{H^2(a)} \,da,
\end{equation*}
where the normalized kernels $W_{r_s}(a)$ and $W_{D_M}(a)$ are defined in Equations~(\ref{eq:nwfcsh}) and \mbox{(\ref{eq:WDM})}, respectively
\begin{equation*}
W_{r_s}(a)
=
\frac{1}{r_s}\frac{c_s(a)}{a^2 H(a)},~~W_{D_M}(a)
=
\frac{1}{D_M\,a^2 H(a)}.
\end{equation*}

These expressions define linear response functionals that act on perturbations of $H^2(a)$, with~normalized weight functions encoding the temporal sensitivity of the observables $r_s$ and $D_M$.  Since both observables depend on the expansion history through integrals over $1/H(a)$, the~angular scale $\theta_*$ is sensitive to perturbations in the expansion
history $H(a)$ over different cosmic epochs, with~different effective
response windows for $r_s$ \mbox{and $D_M$ \cite{Hu:1995en, Planck:2018vyg}. }

From Equation~(\ref{eq:rss}) and the definition of the sound speed, Equation~(\ref{eq:csR}), 
 together with $R(a)\propto a$, Equation~(\ref{eq:Ra}), it follows that the sound speed $c_s(a)$ slowly decreases as the Universe evolves toward recombination. Consequently, after~normalization, the~kernel $W_{r_s}(a)$ assigns relatively greater weight to scale factors closer to recombination than to earlier epochs.
This asymmetry plays a central role in the response-window formalism, since it leads to different temporal sensitivities of $r_s$ and $D_M$, thus determining the effective response kernel governing the CMB acoustic-scale~constraint.

\subsection{The Linear Response Formalism for the CMB-Inferred Hubble~Constant}
The CMB acoustic angular scale, Equation~(\ref{eq:theta}), is measured with
sub-percent precision by the $Planck$ mission
~\cite{Planck:2018vyg}, providing a stringent constraint on perturbations of the expansion history. In~the following, we impose the condition that the observed acoustic scale remains fixed. In~first order, this implies the following
\begin{equation}
\frac{\delta\theta_*}{\theta_*}=0,
\end{equation}
which immediately implies
\begin{equation}\label{eq:rsdm}
\frac{\delta r_s}{r_s}
=
\frac{\delta D_M}{D_M}.
\end{equation}

Substituting the first-order responses of the comoving sound horizon and the
comoving angular diameter distance derived in Appendix~A gives
\begin{equation}
\int_0^{a_{\rm rec}}
W_{r_s}(a)
\frac{\delta H^2(a)}{H^2(a)}\,da
=
\int_{a_{\rm rec}}^{1}
W_{D_M}(a)
\frac{\delta H^2(a)}{H^2(a)}\,da .
\end{equation}

Using the expression for $\delta H^2(a)/H^2$ derived in Appendix~B and given in Equation~(\ref{eq:app_delta_H2_over_H2}), we obtain
\begin{equation}
\int_0^{a_{\rm rec}}
\frac{W_{r_s}(a)}{E^2(a)}
\left[
2\frac{\delta H_0}{H_0}
+
\Omega_{{\rm de}0}\delta f(a)
\right]da
=
\int_{a_{\rm rec}}^1
\frac{W_{D_M}(a)}{E^2(a)}
\left[
2\frac{\delta H_0}{H_0}
+
\Omega_{{\rm de}0}\delta f(a)
\right]da.
\label{eq:substitution}
\end{equation}

\begin{figure}[H]
\begin{minipage}{.46\textwidth}
\includegraphics[width=0.94\linewidth]
{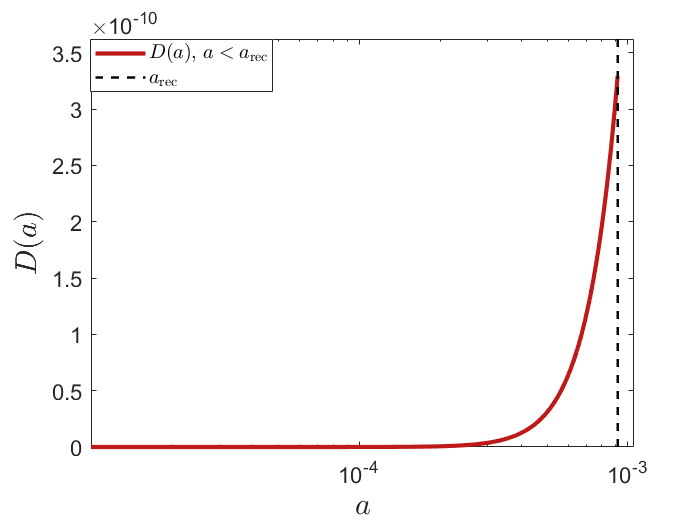}
\includegraphics[width=0.92\linewidth]{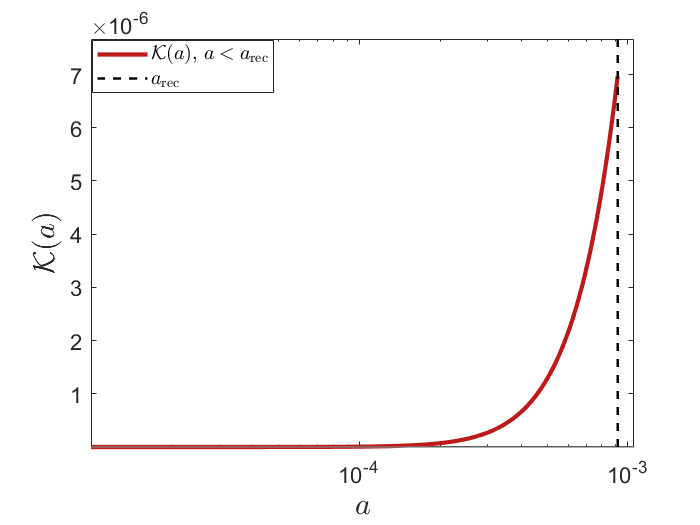}
\end{minipage}
\begin{minipage}{.46\textwidth}
\includegraphics[width=0.94\linewidth]{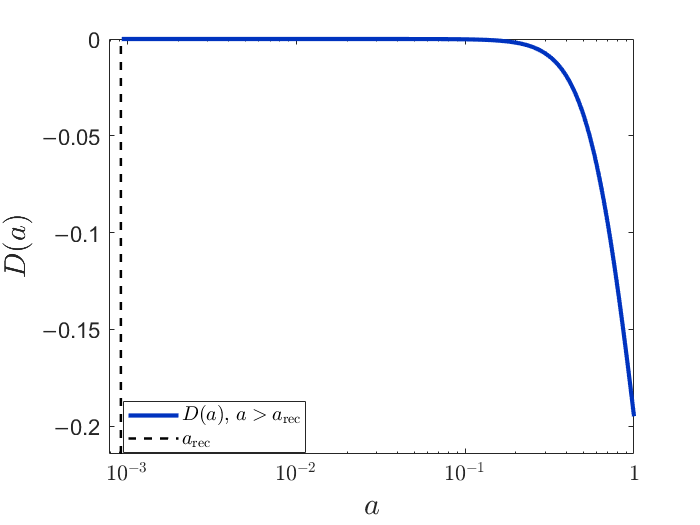}
\includegraphics[width=0.92\linewidth]{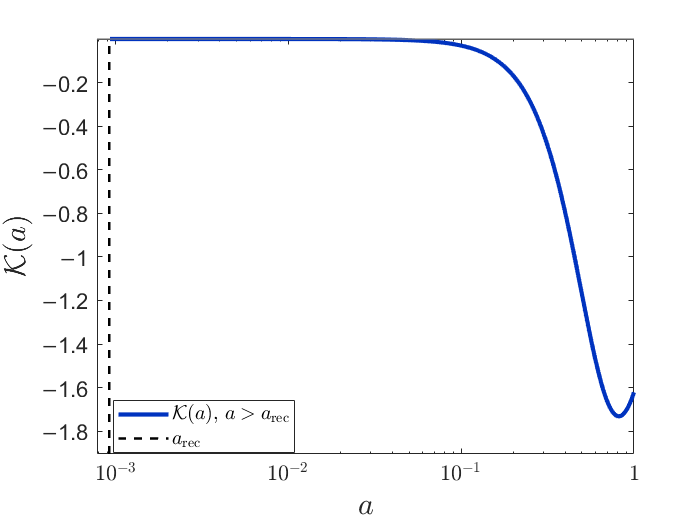}
\end{minipage}
\caption{Response kernel, $\mathcal{K}(a)$, and cumulative normalization factor, $\mathcal{D}(a)$. The~top panel shows the pre-recombination ($a<a_{\rm rec}$) and post-recombination ($a>a_{\rm rec}$) components of the response kernel in the left and right panels, respectively. The~bottom panel shows the corresponding cumulative contributions to $\mathcal{D}(a)$ over the pre- and post-recombination intervals. The~dashed vertical line marks the recombination scale, $a_{\rm rec}$.}
\label{fig:f1}
\end{figure}

We define the corresponding normalization factor (see Figure~\ref{fig:f1}, top panel)
\begin{equation}
\mathcal{D}
\equiv
\int_0^{a_{\rm rec}}
\frac{W_{r_s}(a)}{E^2(a)}\,da
-
\int_{a_{\rm rec}}^1
\frac{W_{D_M}(a)}{E^2(a)}\,da.
\label{eq:D_definition}
\end{equation}

We  also define the response functional\vspace{-3pt}
\begin{equation}
\mathcal{R}[\delta f]
\equiv
\int_{a_{\rm rec}}^1
\frac{W_{D_M}(a)}{E^2(a)}
\delta f(a)\,da
-
\int_0^{a_{\rm rec}}
\frac{W_{r_s}(a)}{E^2(a)}
\delta f(a)\,da.
\label{eq:response_functional}
\end{equation}

Equation~(\ref{eq:substitution}) can then be rearranged as\vspace{-3pt}
\begin{equation}
\frac{\delta H_0}{H_0}
=
\frac{\Omega_{{\rm de}0}}
{2\mathcal{D}}
\mathcal{R}[\delta f].
\label{eq:app_H0_response}
\end{equation}

Consequently, the~response of the CMB-inferred Hubble constant is
\begin{equation}
\frac{\delta H_0}{H_0}
=
\frac{\Omega_{{\rm de}0}}{2\mathcal{D}}
\left[
\int_{a_{\rm rec}}^1
\frac{W_{D_M}(a)}{E^2(a)}
\delta f(a)\,da-
\int_0^{a_{\rm rec}}
\frac{W_{r_s}(a)}{E^2(a)}
\delta f(a)\,da
\right].
\label{eq:app_response_relation}
\end{equation}

This is the response relation that follows directly from the fixed-acoustic-scale condition under the assumption that the physical matter and radiation densities are held fixed when varying $H_0$.

For convenience, we introduce a signed response kernel defined over the complete interval $0<a<1$ (see Figure~\ref{fig:f1}, bottom panel)\vspace{-3pt}
\begin{equation}
\mathcal{K}(a)
\equiv
\frac{1}{\mathcal{D}}
\begin{cases}
-\displaystyle\frac{W_{r_s}(a)}{E^2(a)},
& 0<a<a_{\rm rec},\\[10pt]
\displaystyle\frac{W_{D_M}(a)}{E^2(a)},
& a_{\rm rec}<a<1.
\end{cases}
\label{eq:kernel_definition}
\end{equation}

The response relation then takes the compact linear-functional form
\begin{equation}
\frac{\delta H_0}{H_0}
=
\frac{\Omega_{{\rm de}0}}{2}
\int_0^1
\mathcal{K}(a)\delta f(a)\,da.
\label{eq:dHH01}
\end{equation}

It is important that the integration domain in Equation~(\ref{eq:dHH01}) extends throughout the interval $0<a<1$. The~kernel contains two physically distinct contributions
\begin{equation}
\int_0^1\mathcal{K}(a)\delta f(a)\,da
=
-\frac{1}{\mathcal{D}}
\int_0^{a_{\rm rec}}
\frac{W_{r_s}(a)}{E^2(a)}
\delta f(a)\,da
+
\frac{1}{\mathcal{D}}
\int_{a_{\rm rec}}^1
\frac{W_{D_M}(a)}{E^2(a)}
\delta f(a)\,da.
\label{eq:two_contributions}
\end{equation}

In Equation~(\ref{eq:two_contributions}), the~first term represents the direct response of the sound horizon, whereas the second term represents the response of the comoving distance to the last-scattering surface. The~post-recombination contribution is therefore part of the response relation itself and cannot, in~general, be~omitted.

Equation~(\ref{eq:dHH01}) shows that the CMB constraint is sensitive not to the local value of $\delta f(a)$, but~to its projection onto the full signed response kernel, $\mathcal{K}(a)$. Consequently, different perturbation histories can produce the same shift in the CMB-inferred Hubble constant if they have the same kernel projection. 
The opposite signs of the pre- and post-recombination contributions in Equation~(\ref{eq:two_contributions}) arise from the different roles of the sound horizon and the comoving distance in the fixed-acoustic-scale condition. For~the fiducial cosmology considered here, $\mathcal{D}<0$, so that the resulting kernel is positive before recombination and negative after recombination. A~positive pre-recombination perturbation increases the expansion rate and reduces the sound horizon, giving a positive contribution to the response kernel, whereas a positive post-recombination perturbation reduces the comoving distance and therefore contributes with the opposite sign. The~net response is therefore determined by the combined contribution from the two parts of the kernel. A~negative pre-recombination perturbation increases the sound horizon and therefore contributes negatively to $\delta H_0/H_0$ within the present response relation. However, the~pre-recombination contribution alone does not determine the net shift in $H_0$, since the post-recombination distance contribution is part of the same fixed-acoustic-scale constraint and must be included. The~sign and magnitude of the total response therefore depend on the full temporal profile of $\delta f(a)$ over~$0<a<1$.

The numerical results presented below evaluate this complete response and show that the CMB-inferred $H_0$ is predominantly sensitive to the post-recombination expansion history for the fiducial cosmology. The~magnitude of the response depends substantially on the temporal profile of the perturbation. Since the present analysis is restricted to first order, perturbation amplitudes large enough to produce an $\mathcal{O}(10^{-1})$ fractional shift in $H_0$ are not necessarily within a regime controlled by the present linear treatment; a systematic higher-order response analysis is required to assess the nonlinear~regime.

\subsubsection*{Signed Response and Monotonic~Perturbations}

The response kernel, $\mathcal{K}(a)$, exhibits a single sign transition at
$a=a_{\rm rec}$, separating the pre-recombination and post-recombination
contributions to the acoustic-scale response. As~shown in
Figure~\ref{fig:f1}, the~kernel is positive before recombination,
$\mathcal{K}(a)>0$ for $a<a_{\rm rec}$, and~negative after recombination,
$\mathcal{K}(a)<0$ for $a>a_{\rm rec}$. This sign change reflects the
competition between the sound-horizon and distance contributions and implies
that a vanishing response requires cancellation between contributions
generated at different epochs of the expansion~history.

\begin{figure}[H] 
\centering
\begin{minipage}{.49\textwidth}
\includegraphics[width=\linewidth]{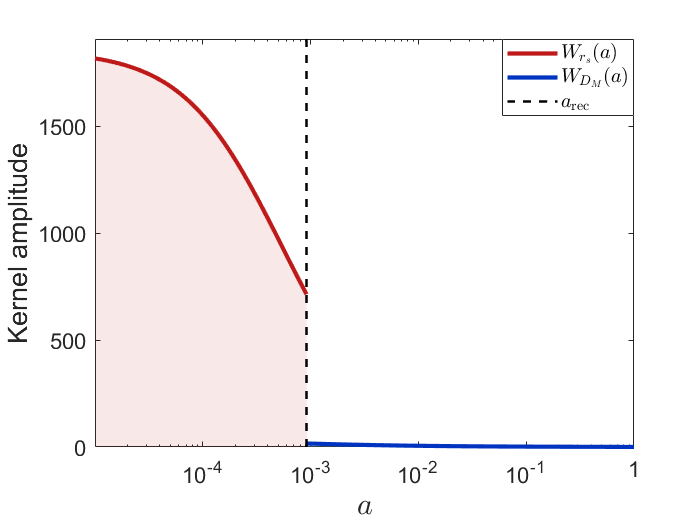}
\includegraphics[width=\linewidth]{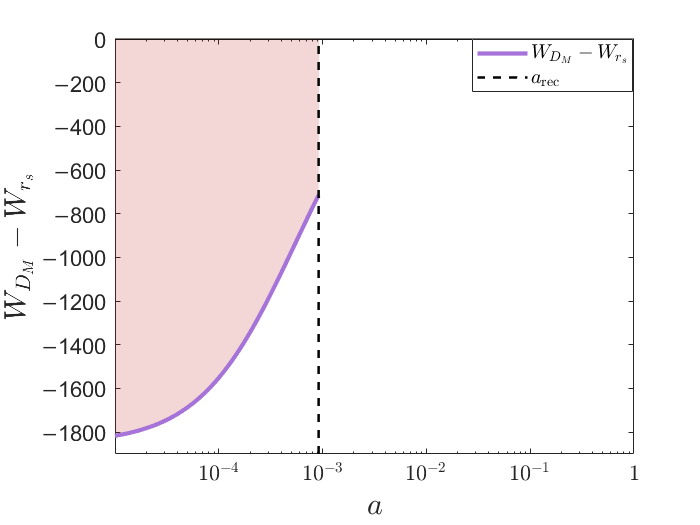}
\end{minipage}
\hfill
\begin{minipage}{.49\textwidth}
\includegraphics[width=\linewidth]{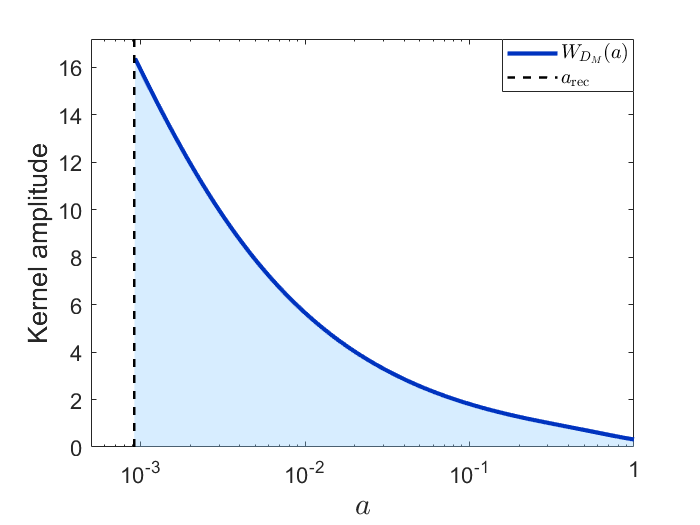}
\includegraphics[width=\linewidth]{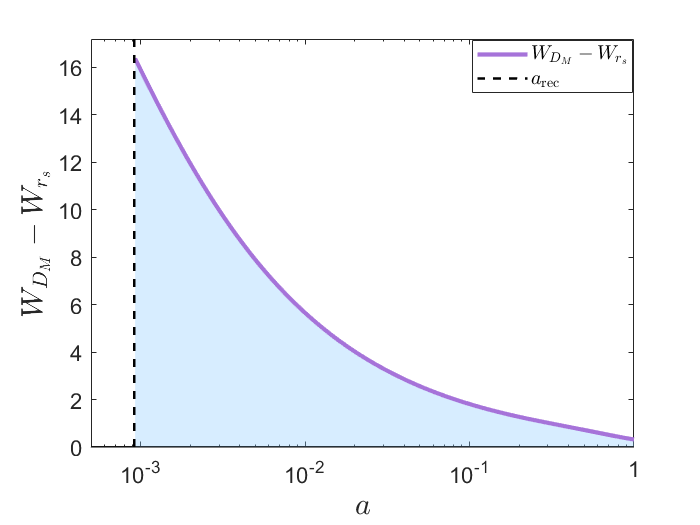}
\end{minipage}
\caption{\textls[-25]{Normalized kernels associated with the comoving sound horizon, $W_{r_s}(a)$, and the comoving angular-diameter distance, $W_{D_M}(a)$, and their signed difference, for the fiducial flat $\Lambda$CDM cosmology with $H_0$~=~$68.91~\mathrm{km\,s^{-1}\,Mpc^{-1}}$} and
$\Omega_{m0}=0.3038$ \cite{DESI:2025hao}.
The~upper-left panel shows the normalized kernels
$W_{r_s}(a)$ (red) and $W_{D_M}(a)$ (blue). The~sound-horizon kernel is
supported exclusively before recombination, $a<a_{\rm rec}$, whereas the
distance kernel is non-zero only after recombination, $a>a_{\rm rec}$.
The~upper-right panel shows a magnified view of the post-recombination
kernel $W_{D_M}(a)$, which reaches its maximum immediately after
recombination and decreases monotonically towards the present epoch.
The~lower-left panel shows the signed difference
$W_{D_M}(a)-W_{r_s}(a)$, while the lower-right panel provides a magnified
view of its post-recombination part, where it reduces to $W_{D_M}(a)$.
The~shaded regions indicate the corresponding contributions, with red and
blue denoting the pre- and post-recombination parts, respectively. The~vertical
dashed line in the panels marks the recombination epoch,
$a_{\rm rec}=(1+z_*)^{-1}$ with $z_*=1090$. The~response kernel governing
the linear CMB acoustic-scale response is obtained by weighting these
normalized kernels by $E^{-2}(a)$, with opposite signs for the
pre- and post-recombination contributions.}
\label{fig:f2}
\end{figure}

Figure~\ref{fig:f2} also reveals the physical origin of the
response-window formalism. Although~the acoustic scale is defined by
Equation~(\ref{eq:theta}), its two constituents probe entirely different stages of
the expansion history. The~sound horizon depends exclusively on the
pre-recombination evolution through the kernel $W_{r_s}(a)$, whereas the
comoving angular-diameter distance receives contributions only from the
post-recombination expansion through $W_{D_M}(a)$. The~two kernels therefore
have disjoint support, meeting only at the recombination boundary. This
separation demonstrates that the sound horizon and the comoving
angular-diameter distance originate from physically distinct epochs of cosmic
expansion. The~acoustic-scale constraint therefore does not probe the
expansion history locally, but~compares two complementary response windows
located on opposite sides of~recombination.

Imposing the observational constraint $\delta\theta_*=0$ combines these two
contributions into a single signed response kernel that encodes the linear
sensitivity of the CMB acoustic scale to perturbations of the expansion
history. The~resulting kernel provides the basis for the functional response
analysis developed~below.

The zero-response condition follows from Equation~(\ref{eq:dHH01}) and can be
written as the signed projection
\begin{equation}\label{eq:zrc}
\int_0^1 \mathcal{K}(a)\,\delta f(a)\,da = 0 .
\end{equation}

Because $\mathcal{K}(a)$ changes sign at $a=a_{\rm rec}$, the~response is
determined by the competition between the pre- and post-recombination
contributions. A~cancellation therefore requires the perturbation to weight
these two regions in a sufficiently specific relative manner. For~a
monotonic perturbation function $\delta f(a)$, the~values of the perturbation
in the two regions are ordered rather than independently adjustable.
Consequently, cancellation is not a generic property of monotonic
perturbations: it can occur only when the amplitude and evolution of
$\delta f(a)$ produce the particular balance required by
Equation~(\ref{eq:zrc}).

This observation does not constitute a strict prohibition of all monotonic
perturbations but rather identifies the tuning required for them to produce a
zero response. In~particular, the~acoustic-scale constraint remains
intrinsically functional: the CMB-inferred value of $H_0$ is determined not
by the perturbation at any single epoch, but~by its  signed projection
onto the response~kernel.

\subsection{Analytical Estimate of the Integrated~Response}

To obtain a simple leading-order estimate of the linear response, we first
consider a smooth perturbation whose variation across the effective response
window is sufficiently small that it may be approximated by a characteristic
value evaluated near recombination
\begin{equation}
\delta f(a)\simeq \delta f(a_{\rm rec}).
\end{equation}

Substitution into the linear response relation,
Equation~(\ref{eq:dHH01}), gives the following.
\begin{equation}\label{eq:lrr}
\frac{\delta H_0}{H_0}
\simeq
\frac{\Omega_{{\rm de}0}}{2}
\delta f(a_{\rm rec})
\int_0^1\mathcal{K}(a)\,da .
\end{equation}

We define the dimensionless integrated response
\begin{equation}
\mathcal{J}\equiv
\int_0^1\mathcal{K}(a)\,da,
\label{eq:integrated_response}
\end{equation}
so that
\begin{equation}\label{eq:Insim}
\frac{\delta H_0}{H_0}
\simeq
\frac{\Omega_{{\rm de}0}}{2}
\mathcal{J}\,
\delta f(a_{\rm rec}).
\end{equation}

Using the definition of the signed response kernel,
Equation~(\ref{eq:kernel_definition}), the~integrated response is
\begin{equation}\label{eq:Insep}
\mathcal{J}=
\frac{1}{\mathcal{D}}
\left[
\int_{a_{\rm rec}}^{1}
\frac{W_{D_M}(a)}{E^2(a)}\,da
-\int_0^{a_{\rm rec}}
\frac{W_{r_s}(a)}{E^2(a)}\,da
\right].
\end{equation}

By construction, the~normalized response windows satisfy 
Equations~(\ref{eq:Nrs}) and~(\ref{eq:Ndm})
\begin{equation*}
\int_0^{a_{\rm rec}}W_{r_s}(a)\,da
=\int_{a_{\rm rec}}^{1}W_{D_M}(a)\,da
=1.
\end{equation*}

The \textls[-15]{normalization factor $\mathcal{D}$ is therefore precisely the
difference between the two $E^{-2}$-weighted} response contributions, Equation~(\ref{eq:D_definition}). 
Consequently,
\begin{equation}
\mathcal{J}=-1.
\label{eq:Jminusone}
\end{equation}

The leading-order estimate of the integrated response therefore reduces to
\begin{equation}\label{eq:final_integrated_estimate}
\frac{\delta H_0}{H_0}
\simeq
-\frac{\Omega_{{\rm de}0}}{2}\,
\delta f(a_{\rm rec}).
\end{equation}

The normalization of the response kernel also clarifies the interpretation
of the integrated response. In~particular, the~quantity $\mathcal{J}$ defined
by Equation~(\ref{eq:integrated_response}) is not a measure of the absolute
magnitude of the physical response.
Using the definition of
$\mathcal{D}$, one finds the \mbox{exact identity}
\begin{equation}
\mathcal{J}
=\int_0^1\mathcal{K}(a)\,da
=-1.
\end{equation}

Thus, the~magnitude of the response is determined not by the integral of the
normalized kernel alone, but~by its projection onto the perturbation
$\delta f(a)$
\begin{equation}
\frac{\delta H_0}{H_0}
=
\frac{\Omega_{{\rm de}0}}{2}
\int_0^1\mathcal{K}(a)\delta f(a)\,da .
\end{equation}

This observation also shows that replacing $\delta f(a)$ by a single
characteristic value over the entire interval $0<a<1$ is, in~general, not a
controlled approximation. The~response kernel has two components with
disjoint support and opposite signs, while their relative contributions are
determined by the background weighting factor $E^{-2}(a)$. The~response
therefore depends on the temporal profile of the perturbation and must, in~general, be evaluated through the full kernel-weighted~projection.

The two contributions are illustrated in Figure~\ref{fig:f1} (bottom panel). The~pre-recombination part is associated with the sound-horizon response, whereas
the post-recombination part is associated with the comoving
angular-diameter-distance response. Although~the corresponding normalized
windows have unit integral, their $E^{-2}(a)$-weighted contributions enter
with opposite signs and are generally unequal. The~normalization factor
$\mathcal{D}$ accounts for this difference, while the perturbation
$\delta f(a)$ determines how strongly each response window is~sampled.

The response formalism developed in the previous sections does not depend
on a specific dark-energy parameterization and can be applied to arbitrary
smooth perturbations of the dark-energy sector. To~investigate the resulting response explicitly, we
introduce a simple family of phenomenological benchmark perturbations around
the \mbox{$\Lambda$CDM~background.}

Our goal is not to construct a new physical dark-energy model, but~rather to
quantify how the CMB-inferred Hubble constant responds to controlled
perturbations of the expansion history. We therefore parameterize the
perturbation of the dark-energy contribution in a simple phenomenological
form
\begin{equation}\label{eq:benchmark}
\delta f(a)=\beta(1-a)^n,
\end{equation}
where $\beta$ is a dimensionless amplitude satisfying $|\beta|\ll1$, while
the positive parameter $n$ controls the temporal profile of the perturbation.
For comparison, Carloni~et~al.~\cite{Carloni:2026ard} recently considered a
phenomenological parametrization of the dark-energy evolution which, in~the
notation used here, can be written as
$f(a)=f_a(1-a)+f_b(1-a)^2$, where $f_a$ and $f_b$ are the coefficients of the
linear and quadratic terms. 

This parametrization allows us to investigate the dependence of the CMB
response on the temporal structure of the perturbation without committing to
a specific physical dark-energy~model.

The parameterization satisfies
\begin{equation}
\delta f(1)=0,
\end{equation}
thereby preserving the normalization $E(1)=1$, and~remains bounded according
to
\begin{equation}
|\delta f(a)|\leq|\beta|,
\qquad 0\leq a\leq1,
\end{equation}
which ensures that the perturbative treatment remains controlled for
$|\beta|\ll1$.

Near recombination,
\begin{equation}
\delta f(a_{\rm rec})
=\beta(1-a_{\rm rec})^n
=\beta\left[1-na_{\rm rec}
+\mathcal{O}\!\left(n^2a_{\rm rec}^2\right)\right].
\end{equation}

Thus, for~moderate values of $n$
\begin{equation}
\delta f(a_{\rm rec})\simeq\beta.
\end{equation}

This relation characterizes the perturbation near recombination, but~does not determine the full response because the response kernel samples both pre- and post-recombination~epochs.

Substituting Equation~(\ref{eq:benchmark}) into the linear response relation gives
\begin{equation}\label{eq:benchmark_response}
\frac{\delta H_0}{H_0}
=
\frac{\Omega_{{\rm de}0}}{2}\,
\beta
\int_0^1
\mathcal{K}(a)(1-a)^n\,da .
\end{equation}

Equivalently, using the explicit form of the response kernel
\begin{equation}\label{eq:benchmark_response_explicit}
\frac{\delta H_0}{H_0}
=
\frac{\Omega_{{\rm de}0}\beta}{2\mathcal{D}}
\left[
\int_{a_{\rm rec}}^1
\frac{W_{D_M}(a)}{E^2(a)}(1-a)^n\,da
-\int_0^{a_{\rm rec}}
\frac{W_{r_s}(a)}{E^2(a)}(1-a)^n\,da
\right].
\end{equation}

Equation~(\ref{eq:benchmark_response}) makes explicit that the response
depends on both the amplitude of the perturbation $\beta$ and its temporal profile
through the kernel-weighted projection. The~profile parameter $n$ therefore
provides a direct way to quantify how different smooth expansion histories
sample the two complementary response~windows.

The benchmark family defined by Equation~(\ref{eq:benchmark}) provides a simple
analytical realization of the response formalism developed in this work.
Although it is not intended to represent a physical dark-energy model, it
provides a controlled framework for studying how the CMB-inferred $H_0$
responds to different smooth perturbation~profiles.

\section{Functional Structure and Degeneracy of the CMB~Response}
\label{section:3}

The linear response equation, Equation~(\ref{eq:dHH01}), defines a linear
functional acting on the space of dark-energy perturbations. The~response
kernel has support on two complementary intervals separated by
recombination: the pre-recombination part is associated with the sound-horizon
response, while the post-recombination part is associated with the
comoving angular-diameter-distance response. Because~these contributions enter
with opposite signs, the~CMB acoustic-scale constraint probes the perturbation
through a signed, kernel-weighted projection rather than through its value at
any particular~epoch.

Consequently, at~linear order, the~CMB acoustic scale is sensitive to
$\delta f(a)$ only through its projection onto the signed response kernel
$\mathcal{K}(a)$. In~particular, all perturbations satisfying the zero-response
condition, Equation~(\ref{eq:zrc}), belong to the null space of the response
functional and produce no first-order shift in the CMB-inferred Hubble
constant.

This immediately implies a functional degeneracy. Any two perturbations
$\delta f_1(a)$ and $\delta f_2(a)$ satisfying
\begin{equation}
\int_0^1
\mathcal{K}(a)\,\delta f_1(a)\,da
=\int_0^1
\mathcal{K}(a)\,\delta f_2(a)\,da
\end{equation}
produce identical shifts in the inferred Hubble constant
\begin{equation}
\left(\frac{\delta H_0}{H_0}\right)_1
=
\left(\frac{\delta H_0}{H_0}\right)_2 .
\end{equation}

Thus, within~the linear approximation, the~CMB acoustic-scale constraint
reduces the infinite-dimensional space of expansion-history perturbations to
a single scalar projection onto $\mathcal{K}(a)$. All components of
$\delta f(a)$ orthogonal to this kernel lie in the null space of the response
functional and are invisible to the CMB acoustic-scale constraint at first
order.

\section{Numerical Validation of the Response-Window~Formalism}
\label{section:4}
The analytical formalism developed in the previous sections leads to several
specific predictions for the response of the CMB-inferred Hubble constant to
perturbations of the dark-energy evolution. In~this section, we test these
predictions numerically and examine how the response depends on the amplitude
and temporal profile of the~perturbation.

The purpose of these tests is not to validate a particular dark-energy model,
but rather to investigate the mathematical properties of the response
functional and its dependence on the temporal structure of $\delta f(a)$.
We therefore consider four complementary families of~perturbations. 

\textls[-25]{The first family consists of smooth monotonic power-law profiles, given by \mbox{Equation~(\ref{eq:benchmark})}} with $n=1,\;2,\;3,\;5,\;10$.
Increasing $n$ progressively suppresses the
perturbation at late times while preserving a smooth monotonic profile. In~Test~3, this sequence is extended to $n=20$ and $50$ to probe the response
to increasingly steep temporal~profiles.

The second family consists of exponentially decaying perturbations
\begin{equation}\label{eq:exp}
\delta f(a)=\beta e^{-\alpha a},
\end{equation}
with $\alpha=2,\;5,\;20$. Increasing $\alpha$ progressively suppresses the
perturbation at larger scale factors, providing a complementary set of
smooth profiles with different \mbox{temporal~localization.}

The third family consists of localized Gaussian perturbations
\begin{equation}\label{eq:Gauss}
\delta f(a)
=\beta
\exp\!\left[
-\frac{(a-a_c)^2}{2\sigma^2}
\right],
\end{equation}
with the centroid specified in units of the recombination scale, $a_{\rm rec}$,
\begin{equation}
x\equiv\frac{a_c}{a_{\rm rec}}\in\{0.2,\,0.3,\,0.5,\,0.7,\,0.9\},
\end{equation}
and fixed width $\sigma=f_\sigma\,a_{\rm rec}$, $f_\sigma=0.05$. 

Finally, we consider three perturbation profiles based on the dark-energy parameterization of Chevallier--Polarski--Linder (CPL) \cite{Chevallier:2000qy,Linder:2002et}
\begin{equation}\label{eq:cpl}
\delta f_{\rm CPL}(a)
=
a^{-3(1+w_0+w_a)}
e^{-3w_a(1-a)}
-1,
\end{equation}
for the representative parameter sets
\begin{align}
(w_0,w_a)&=(-0.9,-0.2),\\
(w_0,w_a)&=(-0.8,-0.5),\\
(w_0,w_a)&=(-1.1,+0.3).
\end{align}

These examples allow the response formalism to be tested against
phenomenologically motivated dark-energy evolutions with different temporal
behaviors. Together, the~four families span smooth monotonic, exponentially
suppressed, temporally localized, and~phenomenologically motivated
perturbations.
In linear order, the~response is therefore given by \mbox{Equation~(\ref{eq:dHH01}).}
Thus, perturbations with the same kernel-weighted projection $\int_0^1 \mathcal{K}(a)\,\delta f(a)\,da$ are predicted
to produce the same first-order shift in $H_0$, irrespective of their
detailed functional form. The~numerical tests below directly examine this
functional prediction and the associated temporal structure of the response.
We test this prediction numerically,
adopting the flat $\Lambda$CDM background with
$\Omega_{r0}=9.2\times10^{-5}$,
$\Omega_\Lambda=1-\Omega_{m0}-\Omega_{r0}=0.6961$,
and $a_{\rm rec}=(1091)^{-1}\simeq9.17\times10^{-4}$,
using fiducial values
$H_0=68.91~\mathrm{km\,s^{-1}Mpc^{-1}}$
and $\Omega_{m0}=0.3038$
from~\cite{DESI:2025hao}.

We perform four numerical tests. Test~1 examines the response to smooth power-law, exponential, and~CPL perturbations and quantifies the relative pre- and post-recombination contributions. Test~2 verifies the
functional degeneracy by rescaling different perturbation profiles to a
common kernel projection. Test~3 quantifies the sensitivity of the response
to the temporal profile by extending the power-law family to increasingly
large values \mbox{of $n$.} Test~4 assesses the accuracy of a simple late-time
approximation to the normalization \mbox{factor $\mathcal D$} by comparing it with
the full numerical~result.

Taken together, these tests probe the principal predictions of the
response-window formalism: the dominance of the post-recombination
contribution to the normalized response, the~dependence of the CMB-inferred
$H_0$ on a single kernel-weighted projection of the perturbation, the~functional degeneracy among profiles with identical projections, the~sensitivity to temporal structure, and~the importance of the full
post-recombination expansion history for the response~normalization.

\subsection*{Localization and Asymmetry of the Response~Window}

The response-window formalism provides not only a linear mapping between
dark-energy perturbations and the CMB-inferred Hubble constant but also
identifies the cosmic epochs over which the response is accumulated. Since
the response kernel is signed, with~the sound-horizon and distance
contributions entering with opposite signs over the pre- and
post-recombination intervals, its temporal structure is characterized
directly from the kernel and its cumulative post-recombination~response.

The dominant post-recombination contribution is characterized by the
normalized magnitude of the response kernel over the interval
$a_{\rm rec}<a<1$. We define the effective scale factor by
\begin{equation}
a_{\rm eff}
=
\frac{
\displaystyle\int_{a_{\rm rec}}^1
a[-\mathcal{K}(a)]\,da}
{\displaystyle
-\int_{a_{\rm rec}}^1\mathcal{K}(a)\,da},
\label{eq:aeff}
\end{equation}
with the corresponding effective redshift
$z_{\rm eff}=a_{\rm eff}^{-1}-1$.

To quantify how the dominant response accumulates with the scale factor, we
introduce the cumulative post-recombination response
\begin{equation}
F(a)
=
\frac{
\displaystyle\int_{a_{\rm rec}}^a
[-\mathcal{K}(a')]\,da'}
{\displaystyle
-\int_{a_{\rm rec}}^1\mathcal{K}(a')\,da'},
\qquad
a_{\rm rec}\leq a\leq1.
\label{eq:cumulative_response}
\end{equation}

This function increases monotonically from zero at recombination to unity
at the present epoch and provides a direct measure of how the dominant
post-recombination response is accumulated in time. The~effective scale
factor $a_{\rm eff}$ represents the centroid of this response rather than
the location of its maximum, with~the corresponding $z_{\rm eff}$ giving
the effective~redshift.

\section{Results and~Discussion}\label{section:5}
The response-window formalism developed in this work provides a compact and physically transparent description of how small perturbations of the dark-energy density affect the Hubble constant inferred from the CMB acoustic scale. Within~the linear-response regime, the~effect of an arbitrary perturbation $\delta f(a)$ is expressed as a linear functional weighted by the signed response kernel $\mathcal{K}(a)$, as~given by Equation~(\ref{eq:kernel_definition}). Thus, the~response is completely specified by the projection of $\delta f(a)$ onto $\mathcal{K}(a)$, allowing different dark-energy perturbations and temporal profiles to be compared within a common framework without requiring a separate response derivation for each~parameterization.

The results presented below examine several complementary properties of this response. We first consider a set of smooth benchmark perturbations and investigate how their kernel projections depend on the temporal profiles. We then test the kernel-equivalence property implied by the linear functional structure, namely that perturbations with identical kernel projections produce identical first-order shifts in the CMB-inferred $H_0$. The~dependence on temporal shape is examined further using a one-parameter family of perturbations, while the accuracy of a simple late-time approximation to the response normalization is assessed separately. We subsequently discuss the physical implications of the linear response for late-time dark-energy perturbations and the domain of validity of the first-order approximation. Finally, we examine the temporal localization and the pre- versus post-recombination asymmetry of the response window through its cumulative distribution and effective~epoch.

This organization separates the numerical tests of the formalism from their physical interpretation. The~individual tests are presented first, together with their numerical results, while their broader implications for the temporal sensitivity of the CMB acoustic-scale constraint are discussed~subsequently.

\subsection{Observational Tests of the Response-Window~Formalism}
\label{sec:tests_v2}

\subsubsection{Test 1: Smooth Benchmark~Perturbations}
\label{subsec:test1}

We first consider a set of smooth benchmark perturbations and
evaluate the \mbox{kernel projection}
\begin{equation}
I
\equiv
\int_0^1
\mathcal{K}(a)\,\delta f(a)\,da.
\label{eq:I_tests}
\end{equation}

For a perturbation with amplitude $\beta$, Equation~(\ref{eq:dHH01})
gives
\begin{equation}
\frac{\delta H_0}{H_0}
=
\frac{\Omega_{{\rm de}0}}{2}\,\beta I.
\label{eq:beta_response_tests}
\end{equation}

Table~\ref{table:test1} summarizes the results for power-law,
exponential, and~CPL-type benchmark perturbations. The~contributions from the pre- and post-recombination intervals are listed separately as
$I_{\rm pre}$ and $I_{\rm post}$.

\begin{table}[H]
\caption{Kernel projections $I=\int_0^1\mathcal{K}(a)\delta f(a)\,da$ and corresponding fractional shifts in the CMB-inferred Hubble constant for unit perturbation amplitude, $\beta=1$. The~quantities $I_{\rm pre}$ and $I_{\rm post}$ denote the contributions from the pre- and post-recombination intervals, respectively. For~all benchmark perturbations, the~kernel projection is dominated by the post-recombination~contribution.}
\label{table:test1}
\begin{tabularx}{\textwidth}{lcCCc}
\toprule\noalign{\smallskip}
\boldmath{$\delta f(a)$}
& \boldmath{$I_{\rm pre}$}
& \boldmath{$I_{\rm post}$}
& \boldmath{$I$}
& \boldmath{$\delta H_0/H_0\,(\beta=1)$}
\\
\midrule\noalign{\smallskip}
$(1-a)^1$
& $1.69\times10^{-9}$
& $-0.3151$
& $-0.3151$
& $-0.1097$
\\
$(1-a)^2$
& $1.69\times10^{-9}$
& $-0.1398$
& $-0.1398$
& $-0.0487$
\\
$(1-a)^3$
& $1.69\times10^{-9}$
& $-0.0731$
& $-0.0731$
& $-0.0255$
\\
$(1-a)^5$
& $1.69\times10^{-9}$
& $-0.0265$
& $-0.0265$
& $-0.0092$
\\
$(1-a)^{10}$
& $1.68\times10^{-9}$
& $-0.0047$
& $-0.0047$
& $-0.0016$
\\
$e^{-2a}$
& $1.69\times10^{-9}$
& $-0.2767$
& $-0.2767$
& $-0.0963$
\\
$e^{-5a}$
& $1.69\times10^{-9}$
& $-0.0562$
& $-0.0562$
& $-0.0196$
\\
$e^{-20a}$
& $1.67\times10^{-9}$
& $-0.0009$
& $-0.0009$
& $-0.0003$
\\
CPL $(-0.9,-0.2)$
& $-1.34\times10^{-9}$
& $-0.0613$
& $-0.0613$
& $-0.0213$
\\
CPL $(-0.8,-0.5)$
& $-1.68\times10^{-9}$
& $-0.0890$
& $-0.0890$
& $-0.0310$
\\
CPL $(-1.1,+0.3)$
& $5.24\times10^{-8}$
& $+0.0213$
& $+0.0213$
& $+0.0074$
\\
\noalign{\smallskip}\bottomrule
\end{tabularx}
\end{table}

The results show that the kernel projection depends strongly on the temporal
profile of the perturbation when the amplitude is fixed. For~the power-law
family, the~magnitude of the projection decreases rapidly with increasing
$n$, from~$|I|=0.3151$ for $(1-a)^1$ to $|I|=0.0047$ for $(1-a)^{10}$.
Thus, the~corresponding projections differ by a factor of \mbox{approximately
$67$}. A~similar dependence on the temporal profile is found for the
\mbox{exponential} and CPL-type perturbations. Across the benchmark set, the~resulting fractional shifts in $H_0$ for $\beta=1$ span approximately
$3\times10^{-4}$--$10^{-1}$ in~magnitude.

This strong variation is a consequence of the temporal weighting encoded in
the response kernel. In~particular, increasing the power $n$ progressively
suppresses the perturbation at late times, thereby reducing its overlap with
the post-recombination part of the kernel. The~exponential profiles exhibit
the same qualitative behavior, while the CPL-type perturbations demonstrate
that different combinations of temporal evolution can produce either
negative or positive kernel~projections.

The pre-recombination contributions are negligible for all benchmark
perturbations considered here. They remain at the $\sim10^{-9}$ level,
whereas the corresponding post-recombination contributions range from
$\mathcal{O}(10^{-4})$ to $\mathcal{O}(10^{-1})$. Consequently, the~kernel
projection for these smooth perturbations is overwhelmingly determined by
their behavior after recombination, where the $D_M$ contribution carries
the dominant~weight.

Test 1 therefore demonstrates that the response of the CMB-inferred
Hubble constant is not characterized by the perturbation amplitude alone.
At fixed amplitude, substantially different temporal profiles can lead to
very different kernel projections and hence to very different shifts in
$H_0$. The~next test examines the complementary question of whether
different profiles can nevertheless produce the same response when their
kernel projections are~matched.

\subsubsection{Test 2: Kernel~Equivalence}
\label{subsec:test2}
Equation~(\ref{eq:dHH01}) shows that, at~linear order, the~response depends on a perturbation only through its projection onto the
kernel. Thus, two perturbations satisfying
\begin{equation}
\int_0^1
\mathcal{K}(a)\delta f_1(a)\,da
=
\int_0^1
\mathcal{K}(a)\delta f_2(a)\,da
\label{eq:kernel_equivalence}
\end{equation}
produce the same fractional shift in the CMB-inferred Hubble constant within the linear-response~approximation.

We test this property numerically by rescaling different perturbation
profiles to a common reference projection
\begin{equation}
I_{\rm ref}=-3.152\times10^{-3},
\end{equation}
corresponding to the reference perturbation $(1-a)^1$ with
$\beta_{\rm ref}=0.01$. The~resulting equivalent amplitudes and fractional
shifts in $H_0$ are listed in Table~\ref{table:test2}.

\begin{table}[H]
\caption{Kernel-equivalence test. Each perturbation is rescaled to the
common reference projection $I_{\rm ref}=-3.152\times10^{-3}$,
corresponding to $(1-a)^1$ with $\beta_{\rm ref}=0.01$. The~resulting
fractional shifts in the CMB-inferred Hubble constant are identical to
numerical precision, demonstrating the linear equivalence of perturbations with the same projection onto the response kernel.}
\label{table:test2}
\begin{tabularx}{\textwidth}{LCCC}
\toprule\noalign{\smallskip}
\boldmath{$\delta f(a)$}
& \boldmath{$\beta_{\rm equiv}$}
& \boldmath{$\delta H_0/H_0$}
& \boldmath{$|\Delta/{\rm Ref}|$}
\\
\midrule\noalign{\smallskip}
$(1-a)^1$ (ref.)
& $1.000\times10^{-2}$
& $-1.0969\times10^{-3}$
& $0$
\\
$(1-a)^2$
& $2.254\times10^{-2}$
& $-1.0969\times10^{-3}$
& <$10^{-15}$
\\
$(1-a)^5$
& $1.191\times10^{-1}$
& $-1.0969\times10^{-3}$
& <$10^{-15}$
\\
$e^{-2a}$
& $1.139\times10^{-2}$
& $-1.0969\times10^{-3}$
& <$10^{-15}$
\\
$e^{-5a}$
& $5.608\times10^{-2}$
& $-1.0969\times10^{-3}$
& <$10^{-15}$
\\
\noalign{\smallskip}\bottomrule
\end{tabularx}
\end{table}
\textls[-15]{The resulting fractional shifts agree to numerical precision for all
perturbation profiles considered. This agreement follows directly from the linear-functional structure of \mbox{Equation~(\ref{eq:dHH01})} and provides a numerical consistency check of the \mbox{response-kernel~implementation.}}

More importantly, the~test demonstrates a functional degeneracy of the
acoustic-scale response: perturbations with different temporal profiles are indistinguishable in linear order whenever their projections onto
$\mathcal{K}(a)$ are equal. Thus, the~CMB acoustic-scale constraint does not uniquely determine the temporal structure of a smooth perturbation; it constrains only the particular kernel-weighted combination to which the observable is~sensitive.

\subsubsection{Test 3: Sensitivity to the Temporal~Profile}
\label{subsec:test3}

To quantify the dependence of the response on the temporal profile of a
perturbation, we consider the family
\begin{equation}
\delta f(a)=(1-a)^n
\end{equation}
and define the shape-sensitivity function
\begin{equation}
S(n)
\equiv
\int_0^1
\mathcal{K}(a)(1-a)^n\,da.
\label{eq:Sn}
\end{equation}

The resulting values are listed in Table~\ref{table:test3}.

\begin{table}[H]
\caption{Shape-sensitivity function
$S(n)=\int_0^1\mathcal{K}(a)(1-a)^n\,da$ for the benchmark family
$\delta f=(1-a)^n$. The~function is evaluated using the response kernel
over the full interval $0<a<1$.}
\label{table:test3}
\begin{tabularx}{\textwidth}{CCCc}
\toprule\noalign{\smallskip}
\boldmath{$n$} & \boldmath{$S(n)$} & \boldmath{$S(n)/S(1)$} & \boldmath{\textbf{Relative Reduction in $|S(n)|$}}
\\
\midrule\noalign{\smallskip}
$1$
& $-3.152\times10^{-1}$
& $1.0000$
& $0.0\%$
\\
$2$
& $-1.398\times10^{-1}$
& $0.4436$
& $55.6\%$
\\
$3$
& $-7.314\times10^{-2}$
& $0.2321$
& $76.8\%$
\\
$5$
& $-2.645\times10^{-2}$
& $0.0839$
& $91.6\%$
\\
$10$
& $-4.700\times10^{-3}$
& $0.0149$
& $98.5\%$
\\
$20$
& $-6.084\times10^{-4}$
& $0.0019$
& $99.8\%$
\\
$50$
& $-3.088\times10^{-5}$
& $0.0001$
& $\sim$$100\%$
\\
\noalign{\smallskip}\bottomrule
\end{tabularx}
\end{table}

The response decreases rapidly as the exponent $n$ increases. Relative to
the $n=1$ case, the~magnitude of the projection is reduced to about $1.5\%$
for $n=10$, to~about $0.2\%$ for $n=20$, and~to approximately $10^{-4}$
for $n=50$. Thus, even within this simple one-parameter family, the~kernel projection changes by several orders of magnitude as the temporal profile is~varied.

This behavior follows directly from the temporal structure of the
perturbation and the response kernel. Increasing $n$ progressively
suppresses $\delta f(a)$ at late times, where the post-recombination
contribution to the kernel is largest. As~a result, the~overlap between the perturbation and the dominant part of the response kernel decreases rapidly with increasing $n$.

Test 3 therefore demonstrates that the temporal profile can have a
substantial effect on the linear response even when the perturbation
amplitude is held fixed. The~response is consequently determined by the
kernel-weighted overlap of the perturbation with the expansion history,
rather than by its amplitude alone. This result complements the
kernel-equivalence test: different profiles can have very different
responses at fixed amplitude, while profiles with appropriately rescaled
amplitudes become equivalent when their kernel projections are~matched.

\subsection{Test 4: Accuracy of a Naive Late-Time~Approximation}
\label{subsec:test4}
We next examine the accuracy of a simple analytical approximation for the normalization factor $\mathcal{D}$. In~the post-recombination interval, we replace the full expansion \mbox{history by}
\begin{equation}
E^2(a)\simeq1,
\qquad
a_{\rm rec}<a<1.
\end{equation}

This approximation neglects the time dependence of the expansion rate and therefore removes the cosmological weighting factor $E^{-2}(a)$ from the post-recombination~contribution.

Using the normalization of the $D_M$ response window, Equation~(\ref{eq:Ndm}), 
the post-recombination contribution to the normalization factor is then
approximated by
\begin{equation}
\int_{a_{\rm rec}}^1
\frac{W_{D_M}(a)}{E^2(a)}\,da
\simeq1.
\end{equation}
Since the pre-recombination contribution is negligible, this gives
\begin{equation}
\mathcal{D}_{\rm naive}\simeq-1.
\label{eq:D_naive}
\end{equation}

The full numerical calculation, which retains the complete expansion
history, \mbox{instead gives}
\begin{equation}
\mathcal{D}_{\rm exact}=-0.1950.
\end{equation}

The ratio of the two magnitudes is therefore
\begin{equation}
\frac{|\mathcal{D}_{\rm naive}|}
     {|\mathcal{D}_{\rm exact}|}
\simeq5.1.
\end{equation}

Thus, the~naive approximation overestimates the magnitude of the
normalization factor by approximately a factor of $5.1$.

This comparison demonstrates that the full time dependence of the
expansion rate is essential for an accurate evaluation of the response
normalization. In~particular, the~factor $E^{-2}(a)$ substantially reduces the effective post-recombination contribution relative to the naive estimate. Consequently, the~normalization $\mathcal{D}$ cannot be obtained reliably by replacing the late-time expansion history with
$E^2(a)\simeq1$.

\subsubsection*{Implications for Late-Time Dark-Energy~Perturbations}

The numerical tests demonstrate that the response of the CMB-inferred
Hubble constant can be appreciable for smooth late-time perturbations.
For the benchmark form
\begin{equation}
\delta f(a)=\beta(1-a),
\end{equation}
the response relation gives
\begin{equation}
\frac{\delta H_0}{H_0}
=
-0.1097\,\beta.
\label{eq:linear_beta_result}
\end{equation}

Thus, within~the first-order response approximation, a~perturbation with
unit amplitude would produce a fractional shift of about $11\%$. Conversely, a~fractional shift of magnitude
$|\delta H_0/H_0|\simeq0.08$ would formally correspond to
\begin{equation}
|\beta|
\simeq
\frac{0.08}{0.1097}
\simeq0.73.
\label{eq:beta_hubble_tension}
\end{equation}

This estimate illustrates that the linear response coefficient associated
with a late-time perturbation is not intrinsically small. In~contrast to the
negligible pre-recombination contribution, the~post-recombination part of
the kernel can therefore provide a substantial response when the
perturbation has appreciable support at late times. The~magnitude of the
effect, however, depends strongly on the temporal profile, as~demonstrated
by \mbox{Tests~1 and~3.}

The value $|\beta|\simeq0.73$ should not be interpreted as a quantitative
prediction for a viable dark-energy model. It is an illustrative estimate
obtained by extrapolating the first-order response relation to a relatively
large perturbation amplitude. At~such amplitudes, \mbox{higher-order} terms in the
response expansion may no longer be negligible, and~the perturbed
expansion history must be treated beyond linear order. A~quantitative
assessment therefore requires evaluating the full expansion history of a
specific dark-energy model and confronting it with the relevant
observational~constraints.

The main implication of this analysis is that the CMB acoustic-scale
constraint is not uniformly insensitive to modifications of the expansion
history. Its linear response is strongly suppressed for perturbations
confined to the pre-recombination interval, whereas smooth perturbations
with substantial late-time support can produce a much larger response.
Consequently, whether a given modification can shift the CMB-inferred
$H_0$ is determined jointly by its amplitude and by its temporal overlap
with the post-recombination response~kernel.

\subsection{Localization and Asymmetry of the Response~Window}
The response kernel exhibits a pronounced asymmetry between the
pre- and post-recombination contributions (see Figure~\ref{fig:f1}, bottom
panel). The~kernel changes sign at recombination, reflecting the opposite
signs with which the sound-horizon and distance contributions enter the
response
\begin{equation}
\int_0^{a_{\rm rec}}
\frac{W_{r_s}(a)}{E^2(a)}\,da=
3.30\times10^{-10},
\end{equation}
whereas the post-recombination contribution is
\begin{equation}
\int_{a_{\rm rec}}^1
\frac{W_{D_M}(a)}{E^2(a)}\,da
=
0.1950.
\end{equation}

Consequently,
\begin{equation}
\mathcal{D}=
3.30\times10^{-10}-0.1950
\simeq -0.1950.
\end{equation}

The post-recombination contribution is therefore larger than the
pre-recombination contribution by approximately $5.9\times10^8$. The~normalization factor $\mathcal{D}$ is consequently determined almost
entirely by the post-recombination expansion history. This strong
asymmetry originates from the $E^{-2}(a)$ weighting in the response:
the large expansion rate at early times strongly suppresses the effective
pre-recombination contribution, whereas the post-recombination distance
contribution receives substantially greater~weight.

\begin{figure}[H]
\begin{minipage}{.49\textwidth}
\includegraphics[width=\linewidth]{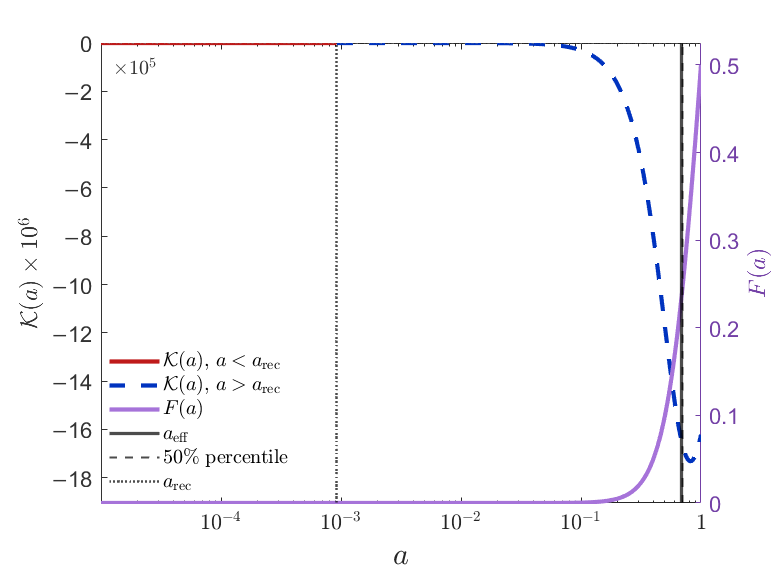}
\end{minipage}
\hfill
\begin{minipage}{.49\textwidth}
\includegraphics[width=\linewidth]{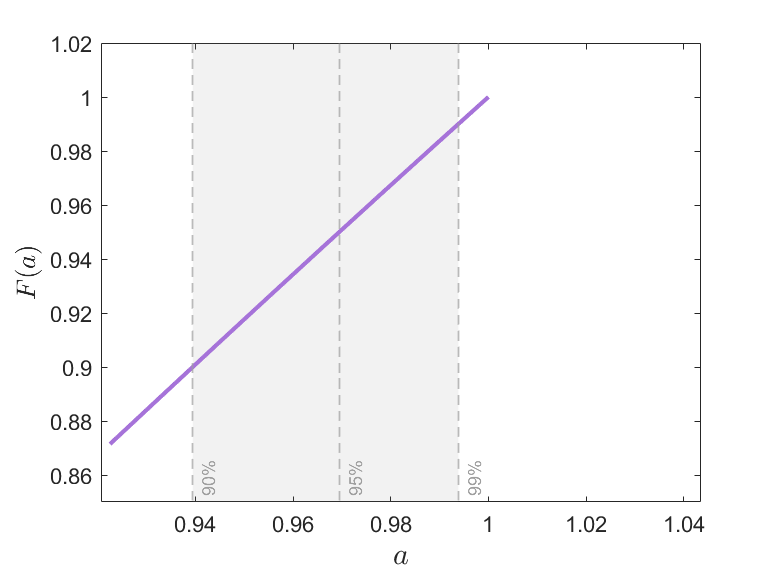}
\end{minipage}
\caption{\textls[-15]{Response kernel $-\mathcal{K}(a)$ over the full domain $a\in[0,1]$ and the cumulative post-recombination response function $F(a)$. The~left panel shows the kernel (purple, left axis) and the cumulative response (blue, right axis) as functions of the scale factor. The~solid black line marks the effective epoch $a_{\rm eff}=0.685$, the~dashed line marks the median response ($F=0.5$), and~the dotted line indicates the recombination scale $a_{\rm rec}$. The~right panel shows the narrow late-time interval between the 90th and 99th cumulative-response levels, spanning $\Delta z\simeq0.058$, with~the 90\%, 95\%, and~99\% milestones marked.}}
\label{fig:f3}
\end{figure}

This asymmetry provides the physical basis for the temporal localization
of the response discussed below. Figure~\ref{fig:f3} (left panel) shows
the response kernel $-\mathcal{K}(a)$ over the full domain $a\in[0,1]$,
together with the cumulative post-recombination response. Because~the
response kernel is signed, $\mathcal{K}(a)$ changes sign across
recombination: it is positive before recombination and negative afterwards.
Consequently, $-\mathcal{K}(a)$ is negative before recombination and
positive~afterwards.

For the kernel considered here, the~effective scale factor defined above
is $a_{\rm eff}=0.6848$, corresponding to
$z_{\rm eff}=0.4602$. The~cumulative post-recombination response
$F(a)$ reaches $50\%$ at
$a_{\rm med}=0.7058$, corresponding to
$z_{\rm med}=0.4168$. Thus, the~effective redshift
$z_{\rm eff}\simeq0.46$ characterizes the centroid of the dominant
post-recombination response rather than the redshift at which the response
is~maximal.

The cumulative response reaches $10\%$ at
$a=0.3999$ ($z=1.5006$) and $50\%$ at
$a=0.7058$ ($z=0.4168$), so the interval between these cumulative-response
levels spans $\Delta z\simeq1.08$. By~contrast, the~$90$--$99\%$
cumulative-response levels are confined to
$a\in[0.9394,0.9938]$, corresponding to
$z\simeq0.0645$--$0.0062$ and $\Delta z\simeq0.0583$.
Thus, this high-response late-time interval is approximately $19$ times narrower than the extended $10$--$50\%$ interval.

These results reveal a hierarchical structure of the dominant
post-recombination response. A~broad moderate-response component extends
from $a\simeq0.4$ toward the median and shifts the centroid toward earlier
times, while a sharply concentrated high-response component is located at
very late times, with~the $90$--$99\%$ cumulative-response interval
lying at $a\gtrsim0.94$. The~effective epoch
$z_{\rm eff}$ therefore represents the centroid of the response rather
than the epoch of maximum sensitivity, whereas the strongest contributions
arise from a much narrower late-time~interval.

\textls[+15]{The pre-recombination sound-horizon contribution is strongly suppressed
by the $E^{-2}(a)$ weighting and is negligible in comparison. Although~the
acoustic scale $\theta_*=r_s/D_M$ depends on the expansion history through
both the sound horizon and the comoving distance, the~response kernel
shows that the linear response to dark-energy density perturbations
is overwhelmingly dominated by the post-recombination expansion history.
In particular, the~strongest contribution arises at very low redshift,
where changes in the late-time expansion directly affect the distance
$D_M$ entering the acoustic-scale constraint.}

\section{Conclusions}\label{section:6}

We have developed a response-window formalism that provides a direct and
model-independent description of how small perturbations of the dark-energy
density are mapped onto the Hubble constant inferred from the CMB acoustic
scale. Starting from the acoustic-scale condition and consistently varying
the expansion history while keeping the physical matter and radiation
densities fixed, we derived a linear response relation in which the
fractional shift in the inferred Hubble constant is determined by a single
kernel-weighted projection of the perturbation $\delta f(a)$. The~resulting
response kernel is signed and extends over the full expansion history, with~the pre- and post-recombination contributions entering with opposite signs.
This formulation separates the cosmological dynamics from the particular
parameterization of dark energy and provides a common framework for
comparing perturbations with different temporal~structures.

A central result of the analysis is that the linear response is dominated
by the post-recombination expansion history rather than being localized
around recombination. The~normalization factor is determined almost
entirely by the post-recombination distance contribution, while the
pre-recombination sound-horizon contribution is strongly suppressed by the
full $E^{-2}(a)$ weighting. For~the fiducial cosmology considered here,
the corresponding normalization is $\mathcal{D}=-0.1950$. Replacing the
full expansion history by the approximation $E^2(a)\simeq1$ would instead
give $\mathcal{D}_{\rm naive}\simeq-1$, overestimating the magnitude of the
normalization by a factor of approximately $5.1$. The~full time dependence
of the expansion rate is therefore essential for a quantitative evaluation
of the~response.

The numerical tests provide several complementary checks of the response
formalism. For~smooth benchmark perturbations, including power-law,
exponential, and~CPL-type profiles, the~response was found to depend
strongly on the temporal structure of the perturbation. For~the power-law
family $\delta f(a)=(1-a)^n$, the~magnitude of the kernel projection
decreases from $|I|=0.3151$ for $n=1$ to $|I|=0.0047$ for $n=10$,
corresponding to a factor of approximately $67$. Thus, the~amplitude of a
perturbation alone does not determine its impact on the CMB-inferred
$H_0$; its temporal overlap with the response kernel is equally~important.

The kernel-equivalence test further verifies the defining property of the
linear response. Perturbations with different functional forms were
rescaled so that their kernel projections were identical. Despite their
different temporal behavior and amplitudes, they produced the same
fractional shift in $H_0$ to machine precision. At~first order, the~CMB
acoustic-scale constraint therefore distinguishes perturbations only
through the single \mbox{observable combination}
\begin{equation}
\int_0^1\mathcal{K}(a)\,\delta f(a)\,da.
\end{equation}

The infinite-dimensional space of sufficiently small perturbations is thus
compressed, at~linear order, into~a single kernel~projection.

The shape-sensitivity analysis using the family
$\delta f(a)=(1-a)^n$ further quantifies this temporal selectivity. The~response coefficient $S(n)$ decreases rapidly as $n$ increases:
$S(10)$ is only about $1.5\%$ of $S(1)$, while $S(50)$ is approximately
$10^{-4}$ of $S(1)$. Perturbations with the same early-time normalization
but increasingly suppressed late-time amplitude therefore produce
progressively smaller responses. This behavior directly reflects the
dominant late-time sensitivity of the response~kernel.

The temporal structure of the kernel can be characterized quantitatively
without interpreting the signed kernel as a probability distribution.
The kernel satisfies
\begin{equation}
\int_0^1\mathcal{K}(a)\,da=-1,
\end{equation}
with a negligible positive pre-recombination contribution and a dominant
negative post-recombination contribution. Localization is therefore
characterized by the magnitude of the kernel over the dominant
post-recombination interval $a_{\rm rec}<a<1$. For~the fiducial cosmology,
the effective scale factor is
\begin{equation}
a_{\rm eff}=0.6848,
\qquad
z_{\rm eff}=0.4602,
\end{equation}
while the cumulative post-recombination response reaches $50\%$ at
\begin{equation}
a_{\rm med}=0.7058,
\qquad
z_{\rm med}=0.4168.
\end{equation}

The effective redshift therefore represents the centroid of the dominant
post-recombination response rather than the epoch of maximum~sensitivity.

The cumulative response also reveals a pronounced hierarchical temporal
structure. The~$10\%$ cumulative-response level is reached at
$a=0.3999$ ($z=1.5006$), whereas the $50\%$ level occurs at
$a=0.7058$ ($z=0.4168$), giving a broad interval
$\Delta z\simeq1.08$. In~contrast, the \mbox{$90$--$99\%$} cumulative-response
levels are confined to
$a\in[0.9394,0.9938]$, corresponding to
$z\simeq0.0645$--$0.0062$ and
$\Delta z\simeq0.0583$. Thus, the~strongest part of the response is
concentrated in a much narrower late-time interval. The~broad
moderate-response component at intermediate redshifts shifts the centroid
toward earlier times, while the highest-response contribution is strongly
concentrated close to the present~epoch.

This localization has a direct physical interpretation. Although~the
acoustic scale is defined by the ratio $\theta_*=r_s/D_M$ and therefore
contains both sound-horizon and distance contributions, the~response kernel
shows that, for~the perturbations considered here, the~linear response of
the inferred $H_0$ is overwhelmingly controlled by the post-recombination
distance contribution. The~pre-recombination sound-horizon contribution is
strongly suppressed by the $E^{-2}(a)$ weighting. Consequently, the~fact
that the CMB photons last scattered at high redshift does not imply that
the CMB-inferred Hubble constant is insensitive to late-time changes in the
expansion history. The~comoving distance to last scattering integrates the
expansion history between recombination and the present, and~the response
kernel identifies the late-time portion of this history to which the
inferred $H_0$ is most strongly~coupled.

The benchmark perturbation
\begin{equation}
\delta f(a)=\beta(1-a)
\end{equation}
\textls[-15]{illustrates the possible magnitude of this response. For~this perturbation,
the linear relation is}
\begin{equation}
\frac{\delta H_0}{H_0}=-0.1097\,\beta.
\end{equation}

Within the first-order approximation, an~amplitude
$|\beta|\simeq0.73$ would therefore correspond to a fractional shift of
approximately $8\%$. This demonstrates that the response coefficient
associated with a smooth late-time perturbation is not intrinsically
negligible and can, at~least formally, be large enough to produce a shift
comparable to the observed Hubble-tension scale. This result should not,
however, be interpreted as demonstrating that such a perturbation provides
a viable solution to the Hubble tension. An~amplitude of order unity may
lie outside the regime in which the first-order expansion is quantitatively
accurate, and~a realistic dark-energy model must satisfy the full background
dynamics and all relevant observational~constraints.

The principal result of this work is therefore not the identification of
a particular solution to the Hubble tension, but~the identification and
quantification of the response channel through which late-time dark-energy
physics can affect the CMB-inferred Hubble constant. The~response is
controlled by the overlap between the perturbation and the signed response
kernel. Consequently, two dark-energy models with very different
parameterizations can have nearly identical effects on the inferred $H_0$
if their perturbations have the same kernel projection, whereas models with
similar amplitudes can produce substantially different effects if their
temporal profiles~differ.

At the same time, the~present analysis is explicitly a linear-response
treatment. The~response relation is reliable for sufficiently small
perturbations, whereas amplitudes required to generate an
$O(10\%)$ shift in $H_0$ can approach or exceed the regime in which
higher-order terms may be negligible. The~smallness of the first-order
response does not by itself establish the smallness of higher-order
contributions, since second- and higher-order response kernels have
different functional structures and may become relevant outside the
strictly linear regime. A~systematic higher-order response analysis would
therefore be required to quantify the nonlinear regime, determine whether
the kernel-equivalence relation persists beyond linear order, and~establish
the domain over which the linear response accurately approximates the full
nonlinear expansion history. Such an analysis is beyond the scope of the
present work and is left for future~study.

More generally, the~response-window framework provides a computationally
efficient way to organize broad classes of dark-energy models. Once the
background response kernel has been calculated, the~leading effect of an
arbitrary sufficiently small perturbation can be obtained through a
one-dimensional projection rather than by repeating the full inference
procedure for every functional form. The~formalism therefore provides a
natural framework for comparing dynamical dark-energy models, identifying
their effective epochs of influence, and~determining which temporal
features of the expansion history are actually constrained by the CMB
acoustic~scale.

\textls[+15]{In summary, the~response-window formalism leads to four main conclusions.
First, the~CMB-inferred Hubble constant responds linearly to sufficiently
small dark-energy perturbations through a single signed kernel projection.
Second, the~response depends strongly on the temporal profile of the
perturbation, while perturbations with identical kernel projections are
equivalent at linear order. Third, retaining the complete expansion history
is essential for obtaining the response normalization, with~the
naive approximation overestimating its magnitude by a factor of
approximately $5.1$. Fourth, the~dominant response is concentrated at late
cosmic times, with~an effective redshift $z_{\rm eff}\simeq0.46$ and a
much narrower high-response component at $z\lesssim0.07$. The~CMB acoustic
scale therefore provides a nontrivial linear response channel to late-time
modifications of the expansion history. Establishing the extent to which
this channel can generate phenomenologically viable shifts in $H_0$
requires a systematic treatment of higher-order response terms together
with a direct confrontation of concrete dark-energy models with the full
set of cosmological~observations.}

\vspace{6pt}

\authorcontributions{Conceptualization, O.A. and Ø.G.G.; methodology, O.A.; formal analysis, O.A.; investigation, O.A. and Ø.G.G.; writing: original draft preparation, O.A.; writing: review and editing, O.A. and Ø.G.G.; visualization, O.A. All authors have read and agreed to the published version of the manuscript.}

\funding{This research received no external~funding.}



\dataavailability{No new datasets were generated or analyzed in this study. All numerical results were obtained from analytical calculations performed by the authors using publicly available cosmological parameters from the published literature cited in the References.}

\acknowledgments{The authors thank the referees for careful reading of the manuscript and suggestions that led to significant improvements of the~article.}

\conflictsofinterest{The authors declare no conflicts of~interest.} 

\abbreviations{Abbreviations}{
The following abbreviations are used in this manuscript:\\

\noindent 
\begin{tabular}{@{}ll}
BAO & baryon acoustic oscillations\\
CMB & cosmic microwave background \\
CPL & Chevallier--Polarski--Linder \\
FLRW & Friedmann--Lemaître--Robertson--Walker \\
$\Lambda$CDM &  $\Lambda$ cold dark matter \\
SH0ES & Supernova $H_0$ for the Equation of State 
\end{tabular}
}

\appendixtitles{yes} 
\appendixstart
\appendix
\section{Derivation of the Response Window~Formalism}
\label{app:nn}
\unskip
\subsection{Variation of the Comoving Sound~Horizon}

Starting from Equation~(\ref{eq:rss}) and keeping the recombination scale
factor fixed ($\delta a_{\rm rec}=0$), we assume that only the
expansion history is perturbed, while the sound speed remains unchanged
($\delta c_s(a)=0$). The~first-order variation of the comoving sound
horizon \mbox{is therefore}

\begin{equation}\label{eq:var_rs}
\delta r_s  =
\int_0^{a_{\rm rec}}
\delta\!\left(\frac{c_s(a)}{a^2 H(a)}\right)\,da
=
\int_0^{a_{\rm rec}}
\frac{c_s(a)}{a^2}
\delta\!\left(\frac{1}{H(a)}\right)\,da.
\end{equation}

Using
\begin{equation}
\delta\!\left(\frac{1}{H(a)}\right)
=
-\frac{\delta H(a)}{H^2(a)},
\end{equation}
we obtain
\begin{equation}\label{eq:rs2}
\delta r_s
=
-\int_0^{a_{\rm rec}}
\frac{c_s(a)}{a^2 H^2(a)} \, \delta H(a)\,da.
\end{equation}

In linear order
\begin{equation}
\delta H^2(a)=2H(a)\,\delta H(a),
\end{equation}
or equivalently
\begin{equation}\label{eq:lin_rel}
\delta H(a)
=
\frac{\delta H^2(a)}{2H(a)},
\end{equation}
one finds
\begin{equation}\label{eq:rs3}
\delta r_s
=
-\frac{1}{2}
\int_0^{a_{\rm rec}}
\frac{c_s(a)}{a^2 H^3(a)} \, \delta H^2(a)\,da.
\end{equation}

We therefore introduce the normalized weight function for the comoving sound horizon
\begin{equation}\label{eq:nwfcsh}
W_{r_s}(a)
=
\frac{1}{r_s}
\frac{c_s(a)}{a^2H(a)},
\end{equation}
which is normalized such that
\begin{equation}\label{eq:Nrs}
\int_0^{a_{\rm rec}} W_{r_s}(a)\,da =1.
\end{equation}

Dividing Equation~(\ref{eq:rs3}) by $r_s$ and using the definition of $W_{r_s}(a)$, we obtain
\begin{equation}\label{eq:rs_final}
\frac{\delta r_s}{r_s}
=
-\frac{1}{2}
\int_0^{a_{\rm rec}}
W_{r_s}(a)
\frac{\delta H^2(a)}{H^2(a)}\,da.
\end{equation}

\subsection{Variation of the Comoving Angular Diameter~Distance}

From Equation~(\ref{eq:dms}), keeping the recombination scale factor fixed
($\delta a_{\rm rec}=0$), the~first-order variation of the
comoving angular diameter distance is
\begin{equation}
\delta D_M
=
-
\int_{a_{\rm rec}}^{1}
\frac{\delta H(a)}{a^2 H^2(a)}\,da.
\end{equation}

Dividing by $D_M$, one finds
\begin{equation}
\frac{\delta D_M}{D_M}
=
-\frac{1}{D_M}
\int_{a_{\rm rec}}^{1}
\frac{\delta H(a)}{a^2 H^2(a)}\,da.
\end{equation}

Using Equation~(\ref{eq:lin_rel}), this can be rewritten as
\begin{equation}
\frac{\delta D_M}{D_M}=
-\frac{1}{2}
\int_{a_{\rm rec}}^{1}
\frac{1}{D_Ma^2 H(a)}
\frac{\delta H^2(a)}{H^2(a)}\,da.
\end{equation}

We therefore introduce the normalized weight function for the comoving angular diameter distance
\begin{equation}\label{eq:WDM}
W_{D_M}(a)=
\frac{1}{D_M\,a^2 H(a)},
\end{equation}
which is normalized such that
\begin{equation}\label{eq:Ndm}
\int_{a_{\rm rec}}^{1} W_{D_M}(a)\,da = 1.
\end{equation}

Hence,
\begin{equation}\label{eq:dm1}
\frac{\delta D_M}{D_M}=
-\frac{1}{2}
\int_{a_{\rm rec}}^{1}
W_{D_M}(a)
\frac{\delta H^2(a)}{H^2(a)}\,da.
\end{equation}

The normalized weight functions $W_{r_s}(a)$, Equation~(\ref{eq:nwfcsh}),
and $W_{D_M}(a)$, Equation~(\ref{eq:WDM}), characterize the temporal
sensitivity of the two contributions to the CMB acoustic scale: the comoving sound horizon and the comoving angular-diameter distance. We refer to these normalized weight functions as response windows. The~response kernel entering the fixed-acoustic-scale condition is given by
the signed combination of these response~windows.

\section{Derivation of the Response Relation for the CMB-Inferred Hubble~Constant}
\label{app:response_derivation}

In this Appendix, we provide a detailed derivation of the response relation used to quantify the response of the CMB-inferred Hubble constant to a small perturbation of the late-time expansion history. We explicitly specify which physical quantities are held fixed when varying $H_0$. This point is essential for obtaining a non-vanishing response of the inferred Hubble~constant.

We start from the standard decomposition

\begin{equation}
H(a)=H_0 E(a),
\label{eq:Hubble_par}
\end{equation}
where
\begin{equation}
E^2(a)
=
\Omega_{m0}a^{-3}
+
\Omega_{r0}a^{-4}
+
\Omega_{{\rm de}0}X(a).
\label{eq:app_E2_general}
\end{equation}

For the fiducial $\Lambda$CDM model, the~dark-energy contribution is
constant, corresponding to
\begin{equation}
X(a)=1.
\end{equation}

We therefore define the dimensionless expansion rate of the fiducial
$\Lambda$CDM background as
\begin{equation}
E_{\Lambda{\rm CDM}}^2(a)
\equiv
\Omega_{m0}a^{-3}
+
\Omega_{r0}a^{-4}
+
\Omega_{{\rm de}0}.
\label{eq:app_E2_fiducial}
\end{equation}

A small departure from the fiducial $\Lambda$CDM expansion history is
then parametrized as
\begin{equation}
X(a)=1+\delta f(a),
\label{eq:X_perturbation}
\end{equation}
where $\delta f(a)$ denotes a small perturbation. Thus, the~perturbed
Hubble rate is
\begin{equation}
H^2(a)=
H_0^2
\left[
\Omega_{m0}a^{-3}
+
\Omega_{r0}a^{-4}
+
\Omega_{{\rm de}0}
\left(1+\delta f(a)\right)
\right].
\label{eq:app_H2_perturbed}
\end{equation}

\subsection{Variation of the Density Parameters at Fixed Physical~Densities}
\label{sec:fixed_physical_densities}

Throughout this derivation, $H_0$ is varied while the physical matter
density, $\omega_m$, and~the physical radiation density, $\omega_r$,
are held fixed
\begin{equation}\label{eq:physmrd}
\omega_m \equiv \Omega_{m0}h^2 = {\rm const},
\qquad
\omega_r \equiv \Omega_{r0}h^2 = {\rm const},
\end{equation}
where $h\equiv H_0/100~{\rm km~s^{-1}~Mpc^{-1}}$, while spatial flatness is maintained. Thus, the~corresponding variations of $\Omega_{m0}$, $\Omega_{r0}$, and~$\Omega_{{\rm de}0}$ are not independent, but~are determined by these~constraints.

Therefore, $h \propto H_0$, and, consequently,
\begin{equation}
\frac{\delta h}{h}
=
\frac{\delta H_0}{H_0}.
\label{eq:dh_over_h}
\end{equation}

\subsubsection*{Fixed Physical Matter~Density}
From Equation~(\ref{eq:physmrd}), the~physical matter density is held fixed, so that
\begin{equation}
\delta\omega_m=0.
\end{equation}

Thus,
\begin{equation}
\delta\left(\Omega_{m0}h^2\right)=0.
\end{equation}

Taking the variation gives
\begin{equation}
h^2\delta\Omega_{m0}
+
\Omega_{m0}\delta h^2
=0.
\end{equation}
Since
\begin{equation}
\delta h^2=2h\,\delta h,
\end{equation}
we obtain
\begin{equation}
h^2\delta\Omega_{m0}
+
2\Omega_{m0}h\,\delta h
=0.
\end{equation}

Dividing by $h^2$ yields
\begin{equation}
\delta\Omega_{m0}
+
2\Omega_{m0}
\frac{\delta h}{h}
=0.
\end{equation}

Using Equation~(\ref{eq:dh_over_h}), we therefore find
\begin{equation}
\delta\Omega_{m0}
=
-2\Omega_{m0}
\frac{\delta H_0}{H_0}.
\label{eq:delta_Omega_m0}
\end{equation}

Thus, at~fixed physical matter density, an~increase in $H_0$ is
accompanied by a decrease in the dimensionless matter density
$\Omega_{m0}$.

\subsection{Fixed Physical Radiation~Density}

From Equation~(\ref{eq:physmrd}), the~fixed physical radiation density condition gives
\begin{equation}
\delta\omega_r=0,
\end{equation}
and hence
\begin{equation}
\delta\left(\Omega_{r0}h^2\right)=0.
\end{equation}

Taking the variation gives
\begin{equation}
h^2\delta\Omega_{r0}
+
2\Omega_{r0}h\,\delta h
=0.
\end{equation}

Dividing by $h^2$ and using Equation~(\ref{eq:dh_over_h}), we obtain
\begin{equation}
\delta\Omega_{r0}
=
-2\Omega_{r0}
\frac{\delta H_0}{H_0}.
\label{eq:delta_Omega_r0}
\end{equation}

Thus at~fixed physical radiation density, an~increase in $H_0$ is accompanied by a decrease in the dimensionless radiation density $\Omega_{r0}$.

\subsection{Variation of the Dark-Energy~Density}

For a spatially flat Universe
\begin{equation}\label{eq:flatness_constraint}
\Omega_{m0}
+
\Omega_{r0}
+
\Omega_{{\rm de}0}
=1.
\end{equation}

Varying the terms in Equation~(\ref{eq:flatness_constraint}),
we obtain
\begin{equation}
\delta\Omega_{m0}
+
\delta\Omega_{r0}
+
\delta\Omega_{{\rm de}0}
=0.
\end{equation}
Therefore,
\begin{equation}\label{eq:delta_Omega_de01}
\delta\Omega_{{\rm de}0}
=
-\delta\Omega_{m0}
-\delta\Omega_{r0}.
\end{equation}

Substituting Equations~(\ref{eq:delta_Omega_m0}) and
(\ref{eq:delta_Omega_r0}) into Equation~(\ref{eq:delta_Omega_de01}), gives
\begin{equation}
\delta\Omega_{{\rm de}0}=
2\Omega_{m0}
\frac{\delta H_0}{H_0}
+
2\Omega_{r0}
\frac{\delta H_0}{H_0}
=
2\left(\Omega_{m0}+\Omega_{r0}\right)
\frac{\delta H_0}{H_0}.
\label{eq:delta_Omega_de0}
\end{equation}

From Equation~(\ref{eq:Hubble_par}), we derive the first-order
variation of $H^2(a)$. Retaining terms only to the first order in the
perturbations, we find\vspace{-3pt}
\begin{adjustwidth}{-\extralength}{0cm}
\begin{equation}
\delta H^2(a)
=
2H_0^2E_{\Lambda{\rm CDM}}^2(a)
\frac{\delta H_0}{H_0}
+
H_0^2
\left[
\delta\Omega_{m0}a^{-3}
+
\delta\Omega_{r0}a^{-4}
+
\delta\Omega_{{\rm de}0}
\right]
+
H_0^2\Omega_{{\rm de}0}\delta f(a)
+
\mathcal{O}(\delta^2).
\label{eq:delta_H2_initial}
\end{equation}
\end{adjustwidth}
Here, $\delta f(a)$ is itself a first-order perturbation. Therefore,
the contribution of the dark-energy modification to the first-order
variation is proportional to $\delta f(a)$, rather than
$\left[\delta f(a)\right]^2$. The~term
$\mathcal{O}(\delta^2)$ denotes quadratic and higher-order contributions,
such as $\left[\delta f(a)\right]^2$,
$\left(\delta H_0/H_0\right)^2$, and~$\left(\delta H_0/H_0\right)\delta f(a)$, which are consistently
neglected in the present first-order response~analysis.

Substituting Equations~(\ref{eq:delta_Omega_m0}),
(\ref{eq:delta_Omega_r0}) and~(\ref{eq:delta_Omega_de0}) into Equation~(\ref{eq:delta_H2_initial}), we obtain\vspace{-4pt}
\begin{adjustwidth}{-\extralength}{0cm}
\begin{equation}
\delta H^2(a)
=
2H_0^2
\left[
E_{\Lambda{\rm CDM}}^2(a)
-
\Omega_{m0}a^{-3}
-
\Omega_{r0}a^{-4}
+
\Omega_{m0}
+
\Omega_{r0}
\right]
\frac{\delta H_0}{H_0}
+
H_0^2\Omega_{{\rm de}0}\delta f(a)
+
\mathcal{O}(\delta^2).
\label{eq:delta_H2_substituted}
\end{equation}
\end{adjustwidth}
For the fiducial $\Lambda$CDM background, the~terms proportional to $\delta H_0/H_0$ combine as
\begin{equation}
E_{\Lambda{\rm CDM}}^2(a)
-
\Omega_{m0}a^{-3}
-
\Omega_{r0}a^{-4}
+
\Omega_{m0}
+
\Omega_{r0}
=
\Omega_{{\rm de}0}
+
\Omega_{m0}
+
\Omega_{r0}
=
1.
\end{equation}
Therefore,
\begin{equation}
\delta H^2(a)
=
2H_0^2
\frac{\delta H_0}{H_0}
+
H_0^2
\Omega_{{\rm de}0}\delta f(a)
+
\mathcal{O}(\delta^2).
\label{eq:app_delta_H2_final}
\end{equation}

Dividing Equation~(\ref{eq:app_delta_H2_final}) by Equation~(\ref{eq:Hubble_par}), we obtain\vspace{-3pt}
\begin{equation}
\frac{\delta H^2(a)}{H^2(a)}
=
\frac{1}{E^2(a)}
\left[
2\frac{\delta H_0}{H_0}
+
\Omega_{{\rm de}0}\delta f(a)
\right].
\label{eq:app_delta_H2_over_H2}
\end{equation}

The \textls[-15]{derivation above is consistently restricted to the first order in the
perturbations. The~resulting expression therefore gives the leading
response for sufficiently small perturbations, while the quadratic and
higher-order response terms are beyond the scope of the \mbox{present
analysis.}}


\printendnotes

\begin{adjustwidth}{-\extralength}{0cm}

\reftitle{References}

\PublishersNote{}
\end{adjustwidth}

\end{document}